\documentclass[fleqn,usenatbib]{mnras}

\usepackage{newtxtext,newtxmath}
\usepackage{pdflscape}

\usepackage[T1]{fontenc}

\DeclareRobustCommand{\VAN}[3]{#2}
\let\VANthebibliography\thebibliography
\def\thebibliography{\DeclareRobustCommand{\VAN}[3]{##3}\VANthebibliography}

\usepackage{graphicx}	
\usepackage{amsmath}	
\usepackage{pdflscape}
\usepackage{comment}

\newcommand{\cii}{{\sc [CII]~}}

\newcommand{\irxb}{${\rm IRX}$--$\beta$}
\newcommand{\irx}{${\rm IRX}$}
\newcommand{\muv}{${M_{\rm UV}}$}

\newcommand{\Lir}{$L_{\rm IR}$}

\newcommand{\mstar}{$M_{\star}$}
\newcommand{\lmstar}{${\rm log}_{10}(M_{\star}/{\rm M}_{\odot})$}

\newcommand{\betaUV}{$\beta_{\rm UV}$ }

\title[FIRE UV-FIR offsets]{Illuminating the origin of UV-dust spatial offsets in high-redshift galaxies with FIRE}

\author[R. Fisher et al.]{R. Fisher,$^{1}$\thanks{E-mail: rebecca.fisher-7@postgrad.manchester.ac.uk (RF)}
R. K. Cochrane,$^{1}$ 
R. A. A. Bowler,$^{1}$ 
D. Angl\'{e}s-Alc\'{a}zar,$^{2}$
C. R. Choban,$^{3}$ 
R. Feldmann,$^{4}$\newauthor
L. Liu,$^{5}$
N. C. Roy,$^{2}$
S. G. Phillips,$^{6}$
R. Smit,$^{7}$
M. Stefanon$^{6, 8}$
\\
$^{1}$Jodrell Bank Centre for Astrophysics, University of Manchester, Oxford Road, Manchester M13 9PL, UK\\
$^{2}$Department of Physics, University of Connecticut, 196 Auditorium Road, U-3046, Storrs, CT 06269-3046, USA\\
$^{3}$Department of Astronomy, Indiana University, Bloomington, IN 47405, USA\\
$^{4}$Department of Astrophysics, University of Zurich, CH-8057, Switzerland\\
$^{5}$Department of Physics, Washington University in St. Louis, One Brookings Drive, St. Louis, MO, 63130 USA\\
$^{6}$Departament d’Astronomia i Astrofìsica, Universitat de València, C. Dr. Moliner 50, E-46100 Burjassot, València, Spain \\
$^{7}$Astrophysics Research Institute, Liverpool John Moores University, 146 Brownlow Hill, Liverpool, L3 5RF, UK\\
$^{8}$Unidad Asociada CSIC ”Grupo de Astrofísica Extragaláctica y Cosmología” (Instituto de Física de Cantabria - Universitat de València), Spain
}

\date{Accepted XXX. Received YYY; in original form ZZZ}

\pubyear{2015}

\begin{document}
\label{firstpage}
\pagerange{\pageref{firstpage}--\pageref{lastpage}}
\maketitle

\begin{abstract}
Spatial offsets between rest-frame UV and dust continuum emission in high-redshift ($z\gtrsim5$) galaxies are one of the most intriguing results to emerge from high-spatial-resolution, multiwavelength observations.
In this work, we investigate the prevalence, evolution, and physical nature of UV-FIR spatial offsets in 26 haloes from the {\sc FIRE} high-redshift suite (spanning $z=12$ to $z=5$).  
We find that {\sc FIRE} naturally reproduces the range of offsets observed in high-redshift galaxies of comparable stellar masses from surveys such as REBELS.
Stellar mass is the strongest predictor of whether a galaxy exhibits an offset, with the percentage of snapshots exhibiting an offset $>0.5$~kpc increasing from $<10$ per cent at $\log_{10}(M_{\star}/{\rm M}_{\odot})\simeq5.5$ to almost 100 per cent by $\log_{10}(M_{\star}/{\rm M}_{\odot})\simeq10.5$.
In {\sc FIRE}, we identify two different physical origins for UV-FIR offsets.
Below $\log_{10}(M_{\star}/{\rm M}_{\odot})\simeq8$, offsets are predominantly due to intrinsic spatial separation between UV- and FIR-emitting regions, while above it, spatial variations in dust attenuation, which produce apparent offsets between intrinsically co-spatial emission, start to become increasingly important.
However, intrinsic offsets remain dominant up to $\log_{10}(M_{\star}/{\rm M}_{\odot})\simeq9.5$. 
A cross-correlation analysis shows that intrinsic offsets lag recent ($20$~Myr) star-formation rates by $\simeq40$~Myr, suggesting a stellar feedback-driven origin, while dust-obscuration offsets lead star-formation by $\simeq20$~Myr, following the build-up of dense cold gas.
Finally, we demonstrate that the infrared excess (IRX) can be used to distinguish between the physical mechanisms driving observed UV-FIR offsets in individual galaxies, with larger IRX values indicating a greater contribution from dust-obscuration-driven offsets.
\end{abstract}

\begin{keywords}
dust, extinction -- galaxies: high-redshift
\end{keywords}



\section{Introduction}
High-spatial-resolution, multiwavelength observations from the \textit{James Webb Space Telescope} (\emph{JWST}) and the Atacama Large Millimeter/submillimeter Array (ALMA) are now revealing the internal structure of high-redshift ($z>5$) galaxies for the first time.
One of the most interesting discoveries is that the rest-frame ultraviolet (UV) emission, tracing unobscured star formation, is frequently spatially offset from the far-infrared (FIR) dust continuum emission \citep[e.g.][]{
Capak2015, Koprowski2016, Barisic2017, Faisst2017,
Bowler2018, Bowler2022, Schouws2023, Inami2022, Mitsuhashi2023b, Killi2024, Tamura2023}. 
These UV-FIR spatial offsets typically range between $0.5-4.0$~kpc \citep[$\sim0.1-0.7$~arcsec; e.g.][]{Laporte2017, Inami2022, Killi2024}, although not all galaxies exhibit significant offsets \citep[e.g.][]{Hashimoto2019, Fujimoto2020}.
In some cases, the dust emission is more extended than the rest-UV emission \citep[e.g.][]{Fudamoto2022, Pozzi2024}.
Spatial offsets have also been found between other emission types, such as the rest-UV and FIR emission lines like {\cii}$158~\mu$m \citep[e.g.][]{Carniani2017, Carniani2018}.
These observations raise several important questions: how prevalent are UV-FIR offsets, what physical mechanisms drive them, how do they evolve throughout a galaxy's lifetime, and can observable properties distinguish between the underlying mechanisms?

Dust plays a key role in shaping the observed multiwavelength emission from galaxies by attenuating the rest-frame UV/optical and re-emitting the absorbed radiation at longer wavelengths from the rest-frame mid-infrared (MIR) to FIR.  
At lower redshifts ($z<5$), studies of sub-millimetre galaxies \citep[SMGs; e.g.][]{Hodge2012, Hodge2014, Hodge2016, Li2026} have found that their dust emission is typically more compact and centrally concentrated than the clumpy and spatially-extended rest-UV emission.
With ALMA dust continuum detections now extending up to  $z = 8.31$ \citep{Bakx2020, Tamura2023}, a multiwavelength approach is clearly also needed to constrain the assembly history of dust and stars at higher redshifts \citep[e.g.][]{Zanella2021, Ferrara2022, Smit2026}.
UV-FIR offsets affect the interpretation of galaxy properties from observations, especially those derived from combining rest-UV and FIR tracers.
In particular, the energy balance in spectral energy distribution (SED) fitting codes \citep[e.g.][]{daCunha2008, Boquien2019} implicitly assumes that the UV and FIR emission originates from the same physical regions within galaxies \citep[e.g.][]{Casey2014, Gomez-Guijarro2018, Elbaz2018}. 
Although some studies have argued that SED fitting reliability is independent of UV-FIR spatial offsets \citep[e.g.][]{Haskell2023}, observations of $z\sim3$ sub-millimetre galaxies from the ALESS survey find that stellar masses derived from spatially-resolved SED fitting exceed those derived from integrated fits with a median offset of $\sim0.2$~dex \citep{Li2026}.  This discrepancy is attributed to spatially varying dust attenuation, which causes the integrated SED fitting to underestimate the stellar mass by missing the stellar populations obscured by the densest dust.
Therefore, the impact of inhomogeneous dust distributions and UV-FIR offsets on inferred galaxy properties remains highly uncertain \citep[e.g.][]{Killi2024}.

Two main competing physical origins of spatial offsets between rest-UV and dust continuum emission have been proposed: either physically separated regions of emission (intrinsic offsets), or spatially varying dust attenuation that causes intrinsically co-spatial emission to appear offset. 
Intrinsic offsets may be a result of strong stellar or AGN-driven feedback that displaces the gas and dust away from regions of star formation, or a result of other processes such as mergers and large-scale gas inflows/outflows that change the relative spatial distributions of stars and dust \citep[e.g.][]{Katz2017, Katz2019, Pallottini2019, Tacchella2020, Pallottini2022, Sommovigo2020, Sommovigo2022, Dayal2022, Cochrane2023, Mercedes-Feliz2023}.  
For dust-obscuration-driven offsets, the UV and dust emission may remain intrinsically co-spatial, but differential attenuation shifts the observed UV peak away from the FIR peak since UV photons preferentially escape along channels with low optical depths \citep[which can also be cleared by stellar feedback, e.g.][]{Behrens2018, Arata2019, Cochrane2019}.
Distinguishing between these scenarios with observations alone has proved challenging since the unattenuated rest-UV emission is not directly observable and age-dust degeneracies complicate dust corrections, especially at high redshift.

Simulations provide a unique opportunity to investigate the physical origin of UV-FIR offsets because they allow both the intrinsic and dust-attenuated emission to be analysed simultaneously, with access to the true physical properties, including star formation histories of galaxies.  
Recent studies have successfully reproduced the sizes of offsets observed in massive galaxies at high redshift \citep[e.g.][]{Ocvirk2025, Garaldi2026, Punyasheel2026}.
However, these simulations reach different conclusions about the mechanisms driving offsets.
In the Cosmic Dawn III simulations, offsets are attributed to severe dust extinction in the central regions of galaxies, rather than misalignments between the spatial distribution of dust and young stars \citep{Ocvirk2025}.
Similarly, in FLARES, \cite{Punyasheel2026} find that significant offsets preferentially occur in galaxies that build up their stellar mass earlier and more rapidly, are enriched earlier, and have bluer rest-frame UV slopes, and thus claim that recent star formation has produced dust-attenuated cores, causing displacement of the UV centroid. 
In contrast, work on the THESAN-ZOOM simulations by \cite{Garaldi2026} finds that offsets evolve on the timescale of bursts of star formation, implying that stellar feedback is responsible for the redistribution and/or destruction of dust, driving offsets between the dust continuum and UV emission.
These contrasting conclusions suggest that the inferred origin of UV-FIR offsets may be sensitive to the treatment of dust physics (including its production, growth, destruction, and the methods used for radiative transfer) and stellar feedback in each of these simulations.
These differences are closely linked to the numerical resolution of each simulation.  For example, the Cosmic Dawn III simulation used by \cite{Ocvirk2025} is a large-volume simulation with $\sim$kpc-scale spatial resolution, while \cite{Garaldi2026} uses higher-resolution zoom-in simulations that probe the interstellar medium on smaller spatial scales, allowing for different star formation and stellar feedback prescriptions.
Therefore, it remains uncertain whether UV-FIR offsets are predominantly intrinsic, dust-obscuration-driven, or a combination of both mechanisms.  
Nor is it well understood how their prevalence depends on other galaxy properties or how offsets evolve with time.

\begin{figure*}
    \centering
    \includegraphics[width=\linewidth]{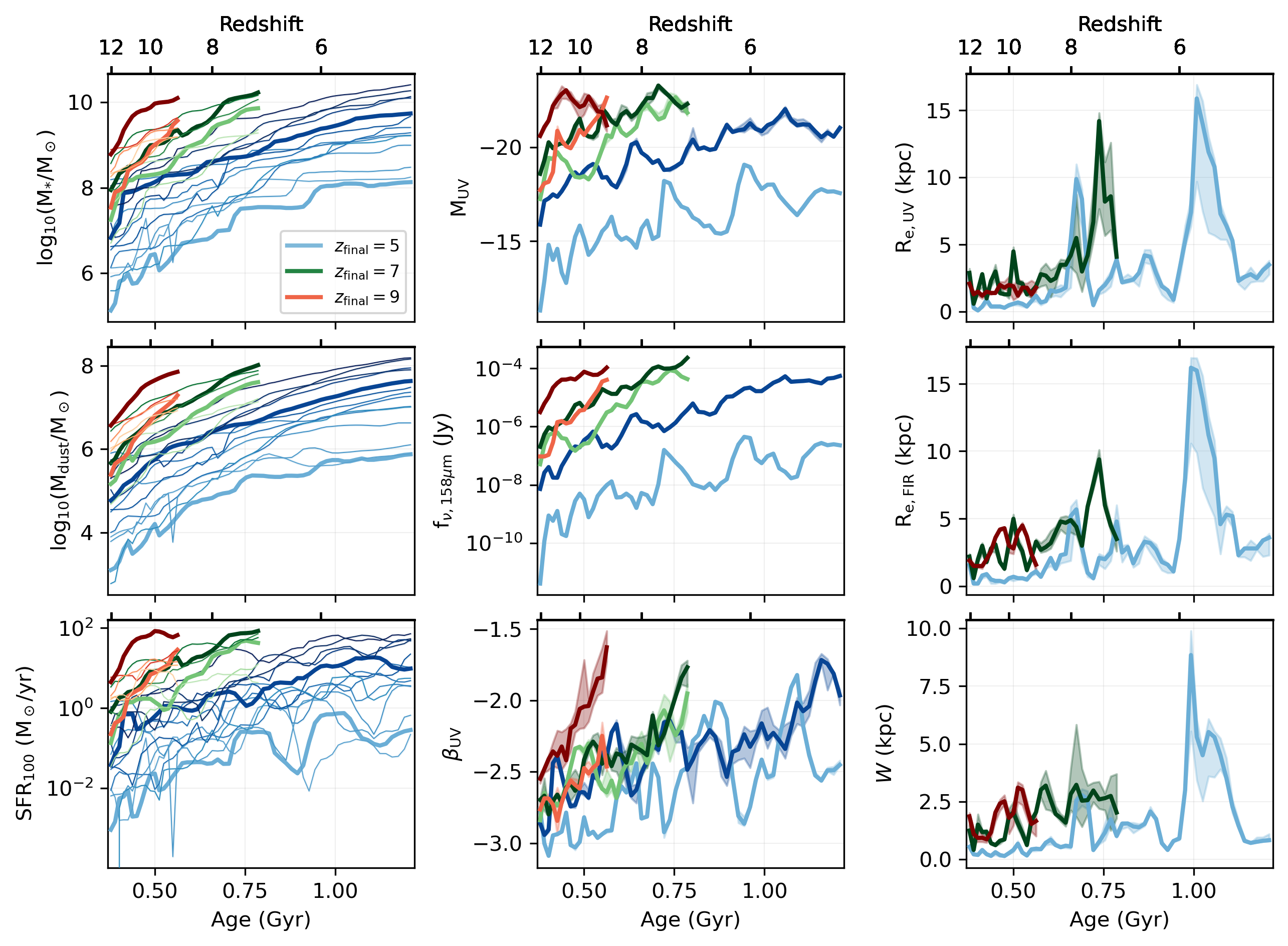}
    \caption{The left column shows the temporal evolution of the stellar mass (\mstar), dust mass ($M_{\rm dust}$, obtained assuming a fixed dust-to-metal mass ratio), and star formation rate averaged over the previous 100 Myr (SFR$_{100}$) for the 26 {\sc FIRE} haloes analysed in this work.
    Galaxies are coloured according to the redshift at which their simulation ends and shaded from light to dark based on their final stellar mass.
    All haloes reach final halo masses in the range $\log_{10}(M_{\rm halo}/{\rm M}_{\odot})=11-12$. 
    For six representative {\sc FIRE} haloes, the middle columns show the median rest-frame UV magnitude ($M_{\rm UV}$), dust continuum flux density at a rest-frame wavelength of $158~\mu$m ($f_{\nu, 158\mu\rm m}$), and rest-frame UV-slope ($\beta_{\rm UV}$). For three of these, we also show the half-light radii at rest-frame UV ($R_{\rm e,~UV}$, measured at $1500$~\AA) and FIR ($R_{\rm e,~FIR}$, measured at $158~\mu$m) wavelengths, and the UV-FIR spatial offset, measured using the Wasserstein metric, $W$ (see Section~\ref{sec:offset_methods}).
    The shaded regions denote the $16^{\rm th}-84^{\rm th}$ percentile range across the seven lines of sight, illustrating the dependence of these observables on viewing angle. The variation between sightlines is largest for the rest-frame UV-derived properties and for the most massive, dust-rich haloes.
    }
    \label{fig:all_prop_vs_time}
\end{figure*}

In this paper, we investigate UV-FIR spatial offsets in galaxies at $z\geq5$ from the {\sc FIRE} (Feedback In Realistic Environments) zoom-in simulations \citep{Hopkins2018}, using {\sc SKIRT} (Stellar Kinematics Including Radiative Transfer) to perform the dust radiative transfer modelling \citep{Camps2015}.
Compared to larger-volume cosmological simulations like Cosmic Dawn, the {\sc FIRE} simulations have a much higher (sub-kpc) spatial resolution and a more detailed treatment of ISM physics, including stellar feedback that is coupled directly to the dense gas that fuels star formation via multiple channels, including supernovae, stellar winds, radiation pressure, and photoionisation \citep{Hopkins2018}.
The higher spatial resolution also captures small-scale, clumpy gas and metal distributions, allowing the effects of these to be modelled in the radiative-transfer post-processing, rather than assuming a smoother, unresolved dust distribution, as in lower-resolution simulations.
By comparing the intrinsic and attenuated rest-UV and FIR emission maps, we can separate offsets caused by true spatial displacement from those caused by dust attenuation. 
We quantify how the prevalence, sizes, and physical origins of offsets depend on galaxy properties and evolutionary stage.
This allows us to provide a framework for observers to inform their interpretation of spatially-resolved observations of high-redshift galaxies from surveys such as ALPINE (ALMA Large Program to Investigate {\cii}at Early Times) at $z=4-6$ and REBELS (Reionization Era Bright Emission Line Survey) at $z\simeq7$, and their higher-resolution follow-ups CRISTAL ({\cii}Resolved Ism in STar-forming gALaxies) and REBELS-HR \citep[REBELS-high-resolution;][Phillips et al. in prep.]{Herrera-Camus2025a, Rowland2024}.    

The structure of this paper is as follows: In Section~\ref{sec:data_and_methods}, we introduce the 26 haloes from the {\sc FIRE} simulations analysed in this work and describe the methods used to measure UV-FIR offsets.
In Section~\ref{sec:results}, we investigate the size distribution of UV-FIR offsets in {\sc FIRE} and provide a detailed comparison to observations from the REBELS and ALPINE surveys.
We then examine the prevalence of offsets as a function of galaxy properties and investigate their physical origins, distinguishing between intrinsic and dust-obscuration-driven offsets.  
We also explore the temporal evolution of UV-FIR offsets, using a cross-correlation lag-time analysis to investigate their relationship with recent star formation.
In Section~\ref{sec:discussion}, we discuss the implications of our findings for the physical processes driving these offsets and compare to other simulation studies.
Finally, we provide a framework for distinguishing between intrinsic and dust-obscuration-driven offsets using observable galaxy properties.  
We summarise our findings in Section~\ref{sec:summary}.
We assume the flat $\Lambda$CDM cosmology with H$_0$ = 69.32 km s$^{-1}$ Mpc$^{-1}$, $\Omega_m=0.2865$, and $\Omega_b=0.04628$ \citep{Hinshaw2013}.
At redshifts $z=12, 7, 5$, a proper distance of $1$~kpc corresponds to angular sizes of $0.266, 0.186, 0.155$~arcsec, respectively.

\section{Data and Methods}
\label{sec:data_and_methods}
\subsection{FIRE simulation data}
The {\sc FIRE} hydrodynamical cosmological zoom-in simulations \citep{Hopkins2014, Hopkins2018} were designed to explore the role of stellar feedback in regulating galaxy formation and evolution. 
The {\sc FIRE} simulations have reproduced a wide range of observed properties of both low- and high-redshift ($z>5$) galaxies, including the UV luminosity function \citep{Ma2019}, the rest-UV-derived cosmic star formation rate density \citep{Sun2023, Feldmann2024}, and the mass-metallicity relation \citep{Marszewski2024, Marszewski2025}, suggesting that the stellar feedback prescriptions are realistic for high-redshift sources.

In this work, we analysed 26 haloes from the {\sc FIRE-2} public data release \citep{Wetzel2023, Wetzel2025} high-redshift suite \citep{Ma2018, Ma2019, Ma2020}.
A summary of the halo properties is shown in Fig.~\ref{fig:all_prop_vs_time}.
We selected the massive haloes, using all those which reach halo masses of $\log_{10}(M_{\rm halo}/{\rm M}_{\odot})\simeq11-12$ by $z=5$ (blue), $z=7$ (green), or $z=9$ (orange/red), since these galaxies reach higher star formation rates and stellar masses, approaching those of observed galaxies from surveys such as ALPINE and REBELS.
This enabled us to make direct comparisons with observational data. 

To track the temporal evolution of these galaxies, we took 57 snapshots between redshifts $z=12$ and $z=5$, resulting in a spacing of $\sim10$~Myr between snapshots. 
The same time sampling was used for haloes whose simulations end earlier (at $z_{\rm final}=7,9$), resulting in fewer snapshots for these.
At each snapshot, the gas and star particles were extracted from the {\sc FIRE-2} simulations, and we performed dust radiative transfer modelling, following the methods described in \cite{Cochrane2019} \cite[see also][]{Cochrane2022, Cochrane2024}.
Star particles were assigned \cite{Bruzual2003} SEDs based on their metallicity and age. 
Dust masses were calculated assuming a fixed dust-to-metal mass ratio of $0.4$\footnote{We note that dust-to-metal ratio values for high-redshift sources are very uncertain \citep[see][and references therein]{Choban2025}; however, the value we use is consistent with that found in the REBELS-IFU galaxies \citep{Algera2025a}.} for gas particles with temperatures $T<10^6$~K \citep{Dwek1998, James2002}.  
Dust grains are modelled assuming a Milky Way composition \citep{Weingartner2001}, including graphite, silicate, and PAH grains.  
In gas with a temperature higher than $10^6$~K, it was assumed that the dust is destroyed \citep{Draine1979, Tielens1994}.
Although not used in this work, we note that when using an evolving dust model, the {\sc FIRE} high-redshift suite simulations underpredict dust masses by $\gtrsim1$~dex at a given stellar mass compared to observations \citep{Choban2025}, although it is unclear whether this discrepancy is purely a problem with the simulations or due to uncertainties on the dust masses inferred from observations. 

The dust attenuation and emission modelling was performed in post-processing using the {\sc SKIRT}-8 Monte Carlo radiative transfer code \citep{Baes2011, Camps2015}. 
{\sc SKIRT} computes the effects of dust absorption, scattering, and re-emission of the absorbed light \footnote{We assume stochastic, not equilibrium, heating of the dust in this work.}, including dust self-absorption, by treating the stellar radiation field as photons flowing through the dusty ISM of a galaxy.  
This produced SEDs and images of the emission morphology at rest-frame UV to FIR wavelengths. 
The wavelength grid of the output SED spans from the rest-frame UV to FIR with $\sim100$ wavelengths uniformly distributed in log space, in addition to FIR wavelengths corresponding to each of the ALMA bands. 
The images produced show the flux that would be received by a detector at $z=0$, with a detector pixel scale that corresponds to a proper length of $\sim100$~pc.
We adopted a field of view with radius $2$~R$_{\rm Vir}$ based on the maximum distances to which we see the gas and dust being blown out in our test runs. 
For each snapshot, we generated seven lines of sight, distributed evenly on a spherical surface around the galaxy, which we found is sufficient to recover the line-of-sight scatter in the observed SEDs.
For a selection of snapshots, we generated 51 lines of sight and found that seven lines of sight recover $> 80$ per cent of the scatter in the rest-UV SED flux and spatial offsets, with better recovery at higher redshifts where the dust contents are lower and the geometry is less complex.  
We also tested that our chosen photon number ($1\times10^6$) yields convergence of the total SED by comparing runs of the lowest redshift snapshot of one halo using five times the number of photons, finding agreement in the SED flux to better than 0.15 per cent.

\subsection{Galaxy-integrated physical and observable properties}
The left column of Fig.~\ref{fig:all_prop_vs_time} shows the temporal evolution of stellar mass ({\mstar}), dust mass ($M_{\rm dust}$), and SFR averaged over the previous $100$~Myr (SFR$_{100}$) for the 26 {\sc FIRE} galaxy haloes studied in this work.
From the output SEDs, we obtained observable properties such as those shown in the middle column of Fig.~\ref{fig:all_prop_vs_time}.
We show the observed rest-frame UV magnitude, {\muv}, in the AB system calculated from the SED flux at rest-frame $1500$~{\AA}, and the FIR flux density at rest-frame $158$~$\mu$m.
We adopted $158$~$\mu$m as the FIR emission wavelength because surveys such as REBELS typically obtain dust continuum observations simultaneously with observations of the [CII]~$158~\mu$m line. 
We calculated the observed rest-UV continuum slope, $\beta_{\text{UV}}$, from the SEDs using the equation
\begin{equation}
    \beta_{\text{UV}} = \frac{\log_{10}(f_{\lambda, 1266~\text{\AA}}) - \log_{10}(f_{\lambda, 3173~\text{\AA}})}{\log_{10}(1266~\text{\AA})-\log_{10}(3173~\text{\AA})},
\end{equation}
where $f_{1266~\text{\AA}}$ and $f_{3173~\text{\AA}}$
are the fluxes at rest-frame wavelengths, $\lambda$, of $1266$~{\AA} and $3173$~{\AA}, respectively \citep[similar to e.g.][]{Liang2021, Nakazato2026}.
This method avoids the wavelength range affected by the $2175$~{\AA} dust bump, which can bias \betaUV measurements.
We caution that comparisons of our derived $\beta_{\text{UV}}$ values with observations should account for differences in wavelength coverage and sampling, which can introduce systematic offsets.
Our SEDs contain no nebular continuum emission, which can redden the rest-UV slope values by $\Delta\beta_{\text{UV}}\simeq0.2-0.4$ \citep[e.g.][]{Cullen2024, Narayanan2025a}, thus our rest-UV slopes are likely to be systematically blue compared to observations.
From the projected emission maps, we measured the half-light radii at rest-frame $1500$~{\AA} and $158 \mu$m using circular-aperture curves of growth centred on the central pixel of each snapshot.  
These measurements are shown in the right column of Fig.~\ref{fig:all_prop_vs_time}.
The \textit{V}-band attenuation magnitude was calculated from the ratio of the intrinsic (unattenuated) to attenuated flux density at rest-frame $5500$~{\AA}.

\begin{figure*}
    \centering
    \includegraphics[width=\linewidth]{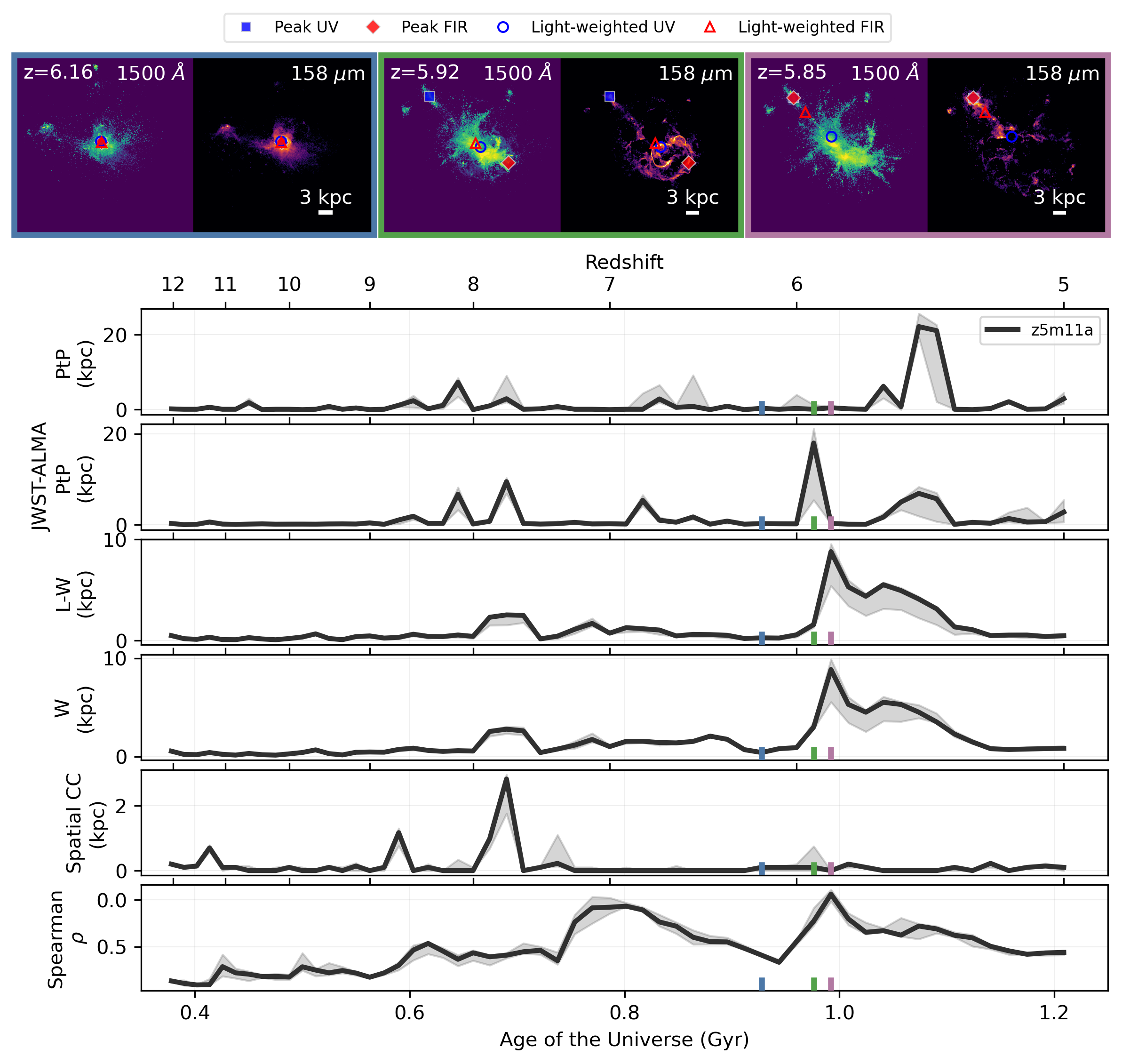}
    \caption{
    Comparison of the six methods we evaluated for measuring the UV-FIR spatial offsets, shown for the halo z5m11a, which reaches $\log_{10}(M_{\star}/{\rm M}_{\odot})=7.54 (8.13)$ at $z=7 (5)$.  
    The panels show the median offsets recovered by each method as a function of time. These are: the peak-to-peak offset measured from unconvolved images with a pixel size of $100$~pc (PtP), the peak-to-peak offset measured from images convolved to \emph{JWST} NIRCam and ALMA resolutions (\emph{JWST}-ALMA PtP), the light-weighted offset (L-W), the Wasserstein metric ($W$), the spatial cross-correlation (Spatial CC), and the Spearman correlation coefficient ($\rho$).
    For the Spearman correlation coefficient, we invert the y-axis since higher degrees of correlation imply smaller spatial offsets.  
    The shaded regions show the $16^{\rm th}-84^{\rm th}$ percentile range across the seven sightlines.  
    Across the top, we show rest-UV and FIR emission maps for three snapshots (with their corresponding times indicated by colour-matched short bars in the lower panels), scaled between the 80th and 99.8th flux percentiles, each with a side length of $4R_{\rm Vir}$.
    The peaks detected by the PtP and L-W methods are shown.
    The UV-FIR spatial offset increases from left to right in these snapshots as stellar feedback redistributes the dust in the lower regions.
    }
    \label{fig:offset_methods}
\end{figure*}

We illustrate the line-of-sight scatter in Fig.~\ref{fig:all_prop_vs_time}.  
As expected, the rest-frame $158~\mu$m FIR dust continuum flux exhibits negligible variation between sightlines, with $16^{\rm th}-84^{\rm th}$ percentile values typically lying $<0.1$~per cent away from the median flux, consistent with the galaxies being optically thin to their own dust emission at these wavelengths. 
In contrast, the rest-UV-derived properties show substantial variation between sightlines owing to dust-star geometry effects and the inhomogeneous dust distribution.  
This variation is generally larger in more massive galaxies, consistent with their higher dust content and more complex structure.
These variations highlight that rest-UV-derived observables can be strongly dependent on the viewing angle and therefore subject to significant observational biases.  

Overall, the physical and observable properties follow the expected trends, with increasingly massive and dust-rich galaxies exhibiting higher but less stochastic SFRs, brighter rest-UV and FIR emission, redder colours, and larger half-light radii.  
However, it is also clear that the galaxies evolve through distinct evolutionary phases, with periods of more rapid stellar mass build-up and metal enrichment (which thus increases the dust mass in our model), and exhibit highly variable star formation activity, which leads to significant fluctuations in the observed luminosities and colours.  
These temporal variations have a strong influence on the detectability of the galaxies in both the UV and FIR.  
These temporal variations motivated us to include in our analysis an investigation of how the UV-FIR offsets depend on the evolutionary phase of our galaxies (see Section~\ref{sec:lag_times}) and the effects of observational biases (see Fig.~\ref{fig:ALPINE_selection_plot}).

\subsection{Measuring offsets}
\label{sec:offset_methods}
Quantifying the spatial offset between the dust continuum and rest-UV emission is central to this work.  
Since the simulated rest-UV and FIR emission often exhibit complex morphologies, as seen in observations of real high-redshift sources \citep[e.g.][]{Bowler2022, Ferreira2023, Hygate2023}, several different methods could be used to quantify their offsets.
We therefore investigated a range of methods and evaluated which most robustly captures the relative spatial distributions of UV and FIR emission by comparing the numerical values and evolution of each metric with the emission maps.
The offsets obtained using each method are illustrated in Fig.~\ref{fig:offset_methods} for an example halo and were calculated as follows:
\begin{itemize}
    \item \textbf{Peak-to-peak} - The spatial offset was defined as the distance between the brightest pixel in the rest-UV image and the brightest pixel in the dust-continuum image, measured from the images at the spatial resolution of the {\sc SKIRT} output ($\sim100$~pc/pixel).  This is a straightforward measurement, but it is only sensitive to the brightest emission regions and ignores the total spatial distribution of the light. 
    This bias towards the brightest emission regions means it can therefore be strongly affected by clumpy or multi-component geometries, such as in the upper right snapshot of Fig.~\ref{fig:offset_methods}.  
    \item \textbf{\emph{JWST}-ALMA peak-to-peak} - The distance between the peak pixels after convolving the rest-UV map to the spatial resolution of the relevant NIRCam band using \texttt{WebbPSF} \citep[PSF FWHM $\simeq0.03-0.06$~arcsec, $0.031$ arcsec/pixel;][]{Perrin2014} and the FIR emission map with a Gaussian beam with FWHM $0.4$~arcsec. These choices approximately match the high-resolution REBELS follow-up observations used for comparison in Section~\ref{sec:obs_comparison} (see Appendix~\ref{appendix:REBELS-HR_offsets} and Phillips et al., in prep.).  This metric most closely replicates observational methods used to measure UV-FIR offsets.  
    \item \textbf{Light-weighted centroid} - The offset between the light-weighted centroids of the rest-UV and FIR images at the spatial resolution of the {\sc SKIRT} output ($\sim100$~pc/pixel).  This method accounts for the full distribution of the light rather than only the brightest regions and generally yields smaller offsets than the peak-to-peak method.  However, for snapshots where the dust is distributed approximately symmetrically around a central UV-bright region (a shell or ring-like morphology), the centroids can become aligned, underestimating the true spatial separation, as illustrated in the top middle panel of Fig.~\ref{fig:offset_methods}.
    Here we see that the centroid positions remain close, despite the spatial distributions clearly being different.  
    \item \textbf{Wasserstein metric} (or earth mover's distance) - This distance quantifies the similarity between the rest-UV and FIR emission distributions by calculating the minimum cost of transforming one distribution into the other, where the cost is given by the amount of flux moved multiplied by the distance it is moved. 
    We computed the Wasserstein distance separately along the $x$ and $y$ directions using the scipy.stats.wasserstein\textunderscore distance implementation by collapsing each image, normalised by its total flux, into a one-dimensional flux distribution.
    The Wasserstein distance along the $x$ direction is given by
    \begin{equation}
        W_x=\sum_i|F_{\rm UV}(x_i)-F_{\rm FIR}(x_i)|\Delta x,
    \end{equation}
    where $F_{\rm UV}$ and $F_{\rm FIR}$ are the cumulative, normalised flux distributions of the UV and FIR images after collapsing them in the $y$ direction.
    The corresponding distance along the $y$ direction, $W_y$, is calculated analogously, and the total Wasserstein distance is then $W$~$=\sqrt{\text{W}_x^2+\text{W}_y^2}$.  Unlike the peak-to-peak and light-weighted methods, the Wasserstein distance is sensitive to differences across the full emission morphology, meaning it correctly identifies a larger morphological difference in the top middle panel of Fig.~\ref{fig:offset_methods}.
    We calculated the distance at the spatial resolution of the {\sc SKIRT} output ($100$~pc/pixel), but note that the values are typically unchanged if we use the images convolved to observed resolutions.  
    However, applying the method to real observations is less straightforward and requires further investigation, beyond the scope of this work, since the contribution of noise and low surface brightness emission creates ambiguity as to which pixels should be included.
    The evolution of $W$ for a subsample of the {\sc FIRE} haloes is shown in the right column of Fig.~\ref{fig:all_prop_vs_time}.
    \item \textbf{Spatial cross-correlation} - We calculated the two-dimensional cross-correlation between the rest-UV and dust-continuum images at the spatial resolution of the {\sc SKIRT} output ($100$~pc/pixel), after normalising each by subtracting its mean and dividing by its standard deviation to ensure the cross-correlation measures the spatial similarity rather than differences in their absolute flux levels or dynamic range, as follows:
    \begin{equation}
        C(\Delta x, \Delta y) = \sum_{x, y} I_{\rm UV}(x, y)I_{\rm FIR}(x+\Delta x, y+\Delta y),
    \end{equation}
    where $I$ is the normalised flux distribution.  We calculated this cross-correlation using a Fourier convolution, resulting in a cross-correlation image.
    The spatial offset is defined as the distance to the peak of the cross-correlation image, which represents the translation that maximises the overlap of the UV and FIR emission distributions. 
    We note that this method implicitly assumes that the two images have similar morphologies and primarily differ by a simple translational shift. 
    It is evident that this assumption is often not the case in our galaxies. 
    \item \textbf{Spearman rank correlation coefficient, $\rho$} - We calculated the Spearman rank correlation between the flux in corresponding pixels of the rest-UV and FIR images at the resolution of the {\sc SKIRT} output \citep[$\sim100$~pc/pixel; see][]{Haskell2023}.  Larger $\rho$ values indicate stronger spatial correlations, while lower values indicate the emission morphologies are more dissimilar. 
\end{itemize}

Fig.~\ref{fig:offset_methods} shows the time evolution of the offsets measured using each method and three rest-frame UV and FIR emission maps for the halo z5m11a.
All of these methods generally exhibit similar temporal evolution, suggesting that they all, to some degree, capture the evolution of UV-FIR offsets.
However, by visual inspection of the morphology differences, we found that in all haloes the Wasserstein metric typically provides the most robust characterisation of the relative spatial distribution of the rest-UV and dust continuum emission since it accounts for the full emission morphology. 
Despite this, we often chose to use the \emph{JWST}-ALMA peak-to-peak offset to aid comparison with observational samples and other simulations, as it most closely reproduces the methods typically used in observational work, enabling a more direct literature comparison.
We did not apply observational detectability or sensitivity limits in this work since these are survey-dependent.
This allowed us to investigate the physical drivers of UV-FIR offsets across a broader parameter space than is accessible with current observations, which are necessarily limited to the brightest objects. 

\section{Results}
\label{sec:results}
With these robust methods for measuring UV-FIR spatial offsets in the {\sc FIRE} galaxies, we investigated how common offsets are as a function of galaxy properties, their typical sizes, and whether they are a persistent or transient phase of galaxy evolution.
Simulations are essential for exploring a broad range of galaxy properties, since observations at $z>5$ are necessarily limited to the brightest and most massive galaxies, resulting in highly biased samples that only probe a narrow region of the parameter space.
Simulations also provide direct access to the true physical properties and evolutionary histories of galaxies.

\subsection{Offset sizes}

\begin{figure}
    \centering
    \includegraphics[width=\columnwidth]{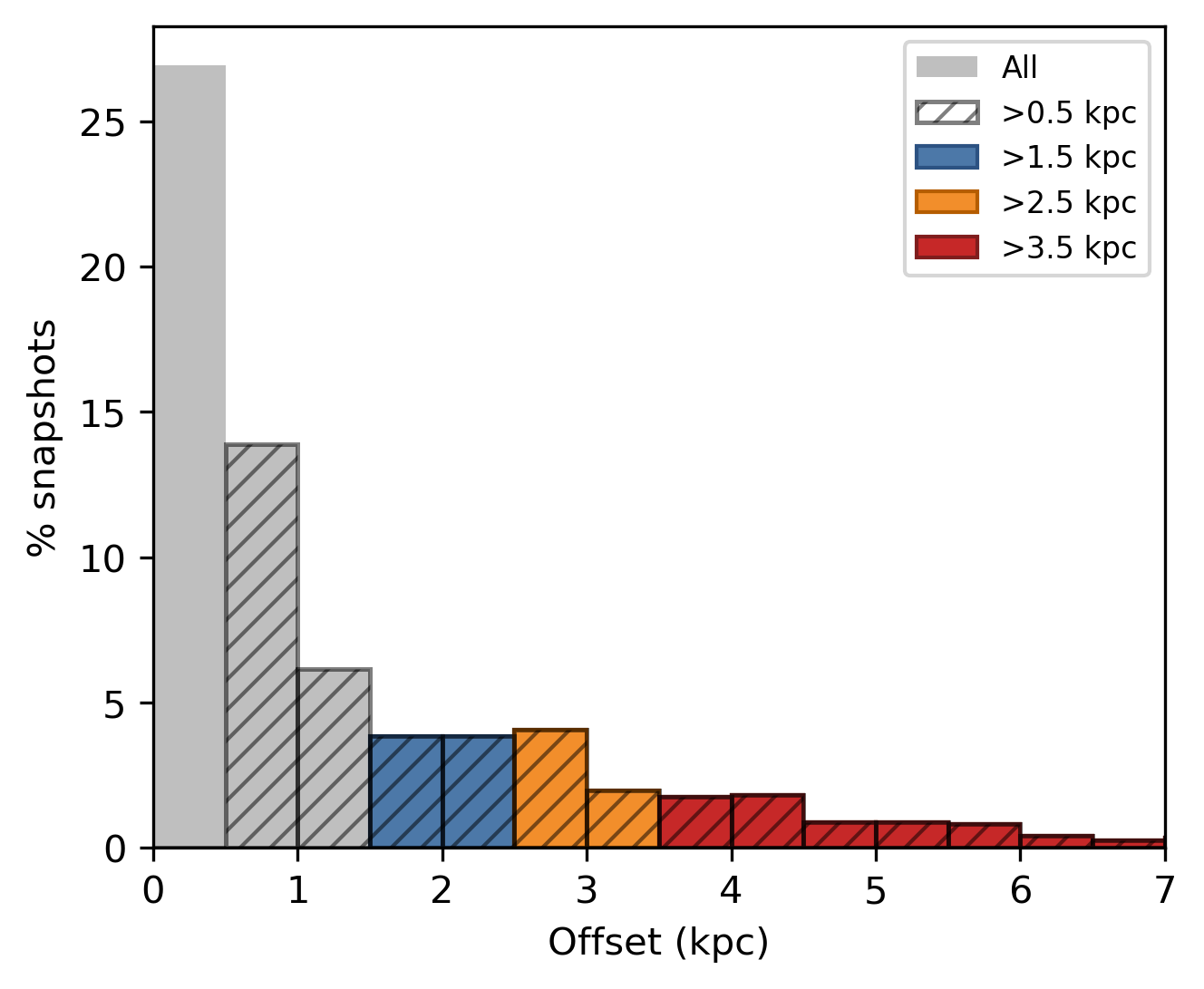}
    \caption{Distribution of observed UV-FIR spatial offsets in the {\sc FIRE} haloes, measured using the \emph{JWST}-ALMA peak-to-peak method. UV-FIR offsets are commonplace in the higher-mass {\sc FIRE} haloes we study in this work, with only $\simeq27$ per cent of snapshots having offsets less than $0.5$~kpc.  However, the percentage of snapshots with offsets decreases with increasing offset size.}
    \label{fig:offset_hist}
\end{figure}

Fig.~\ref{fig:offset_hist} shows the distribution of UV-FIR offset sizes across all snapshots. 
To enable direct comparison with observations, we adopted the \emph{JWST}-ALMA peak-to-peak offset measurement method.
We took $0.5$~kpc as the minimum offset, since this approximately corresponds to the smallest separation that can be resolved with current observational angular resolution capabilities at these redshifts with \emph{JWST} and ALMA.  
UV-FIR spatial offsets are commonplace in the higher-mass {\sc FIRE} galaxies we studied in this work, with only $\simeq27$ per cent of snapshots having offsets smaller than $0.5$~kpc.
However, the distribution is strongly skewed towards smaller offset values.

\begin{figure}
    \centering
    \includegraphics[width=\linewidth]{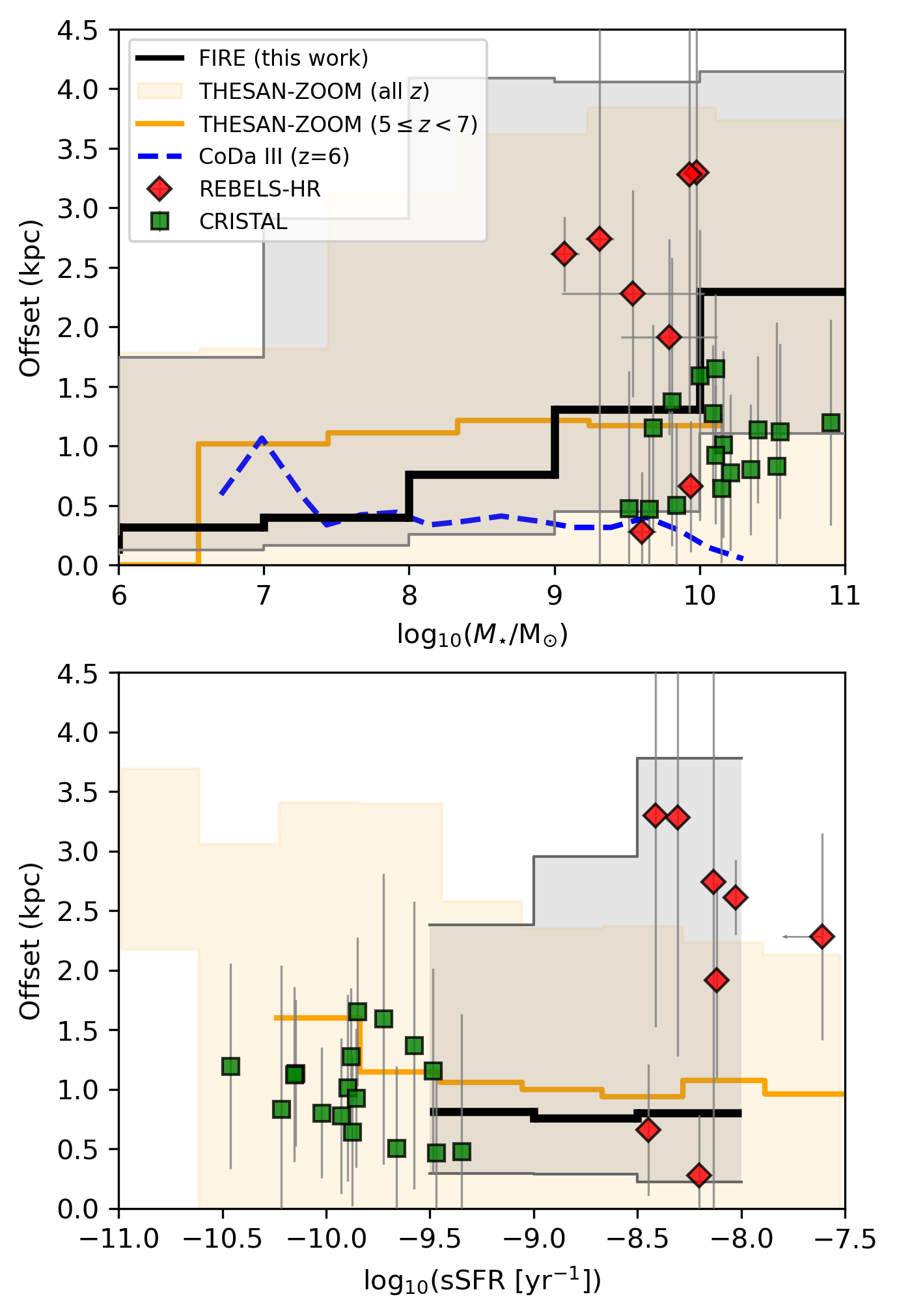}
    \caption{
    Median observed UV-FIR offsets of all snapshots as a function of stellar mass (top) and specific star formation rate (bottom) for the {\sc FIRE} galaxies (black).
    The shaded region indicates the $16^{\rm th}-84^{\rm th}$ percentile range in each bin, and bins that contain fewer than five snapshots are excluded.
    The {\sc FIRE} simulations can reproduce the range of offsets we measure in the REBELS-HR galaxies (red diamonds) and those from the CRISTAL survey \citep[green squares; ][]{Mitsuhashi2023b}.  
    For comparison, results from the THESAN-ZOOM \citep[orange; ][]{Garaldi2026} and Cosmic Dawn III \citep[blue dashed; ][]{Ocvirk2025} simulations are also shown.
    We find that the median UV-FIR offset increases with stellar mass but shows little correlation with specific star formation rate. Interestingly, THESAN-ZOOM and CoDa III show no clear mass dependence.
    }
    \label{fig:offset_size_comparison_sims}
\end{figure}

Before investigating the physical origin of the measured offsets, we first confirmed that the simulations reproduce the range of offset sizes observed in real galaxies.  
Fig.~\ref{fig:offset_size_comparison_sims} shows the median \emph{JWST}-ALMA peak-to-peak UV-FIR offset as a function of stellar mass and specific star formation rate (sSFR = SFR$_{100}/$\mstar).
The {\sc FIRE} simulations reproduce the range of offsets we measured from the REBELS-HR data (see Appendix~\ref{appendix:REBELS-HR_offsets} and Phillips et al. in prep.) and the ALPINE-CRISTAL surveys \citep[][]{Mitsuhashi2023b} at comparable stellar masses and sSFRs \citep{Bowler2023, Fisher2026}, although the simulations do not extend into the lower sSFR range probed by CRISTAL.
The {\sc FIRE} simulations display a similar range of offset sizes to the peak-to-peak offsets measured using mock observations of the THESAN-ZOOM simulations from \cite{Garaldi2026} and show similar average offset sizes of around $\simeq0.8-1.1$~kpc at sSFR between $\log_{10}(\rm sSFR)=-9.5$ and $-8.0$.
However, {\sc FIRE} predicts smaller median offsets at lower stellar masses and a steeper correlation with stellar mass than THESAN-ZOOM.  
In contrast to both of these models, the Cosmic Dawn III simulation results from \cite{Ocvirk2025} predict systematically smaller offsets.  
These differences likely reflect the variations in the numerical resolutions, stellar feedback prescriptions, and dust physics between the simulations.
Differences in the radiative transfer methods may also contribute.
We will discuss these differences in more detail in Section~\ref{sec:discussion_other_sims}. 
The good agreement between the {\sc FIRE} simulations and observed UV-FIR offsets, combined with the ability to probe a wider range of galaxy properties than observations, demonstrates that the {\sc FIRE} simulations are well-suited for investigating the physical origin of UV-FIR spatial offsets observed at $z\simeq5-7$.  

\begin{figure}
    \centering
    \includegraphics[width=\linewidth]{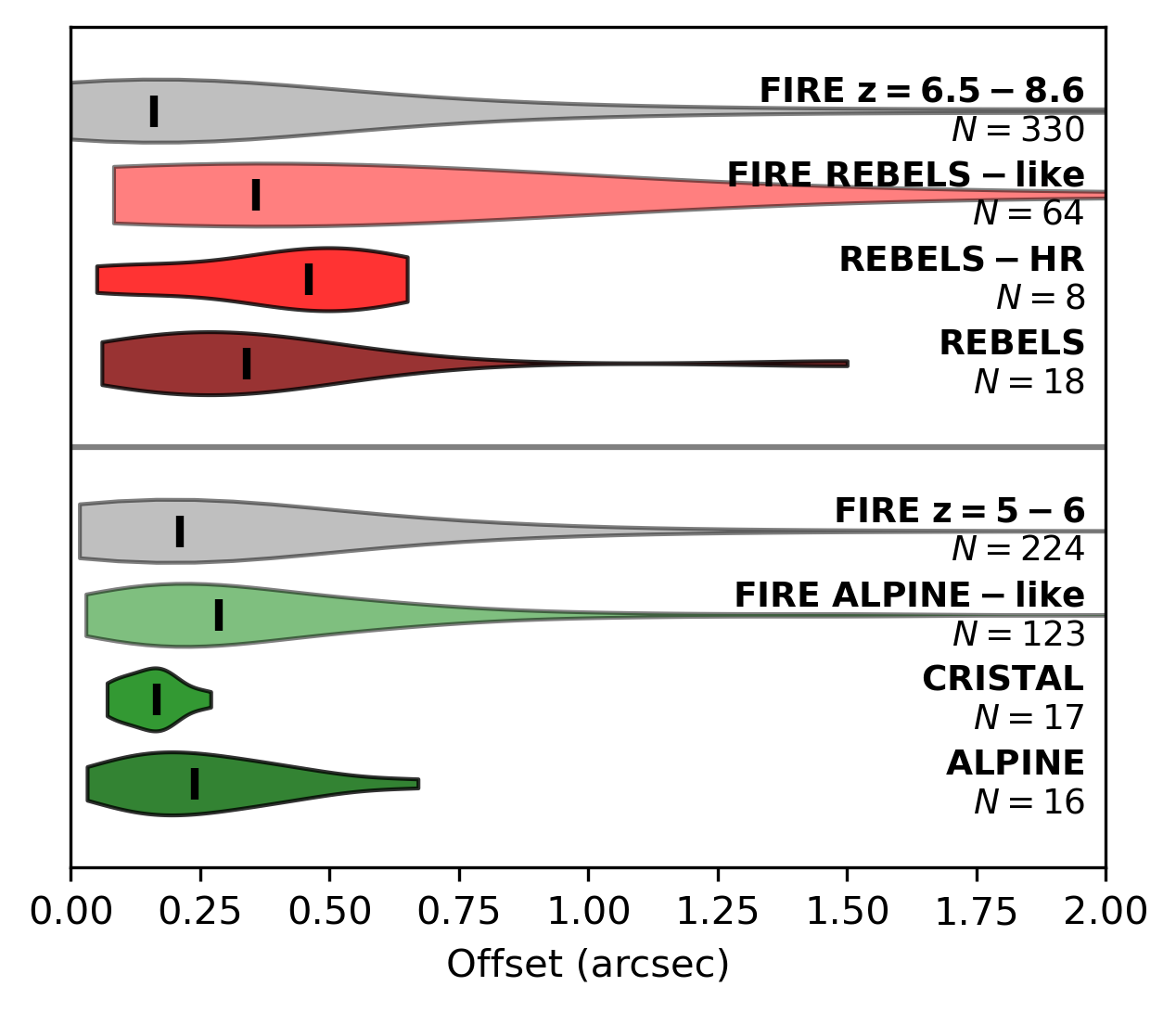}
    \caption{Comparison of the \emph{JWST}-ALMA peak-to-peak UV-FIR spatial offset size distributions in {\sc FIRE} to the REBELS and ALPINE galaxy observations.
    The grey distributions show the median offsets measured for all the {\sc FIRE} snapshots at the corresponding redshifts.
    The pale-coloured distributions show the {\sc FIRE} snapshots that meet the $M_{\rm UV}$ selection limits of the REBELS and ALPINE surveys.  
    The darker coloured distributions show the observed offsets from REBELS \citep{Inami2022}, REBELS-HR (see Appendix~\ref{appendix:REBELS-HR_offsets}), ALPINE \citep{Killi2024}, and CRISTAL \citep{Mitsuhashi2023b}.
    The number of snapshots or galaxies included in each distribution is shown on the right-hand side.
    The observational selection criteria select UV-bright, massive galaxies, resulting in the median offset being larger than the full population at the same redshift.  
    The median offset from the {\sc FIRE} simulations shows particularly good agreement with the REBELS offset distributions.  
    The observed offset distributions lack the tail towards higher offsets, which may be a result of the smaller sample sizes or sensitivity limits that prevent the detection of the fainter emission in the phases of galaxy evolution when the offsets are largest.
    }
    \label{fig:ALPINE_selection_plot}
\end{figure}

\subsection{Comparison to observations}
\label{sec:obs_comparison}
We then directly compared the offset size distributions of the simulations with the results of observational surveys to investigate the observational selection biases.
We compared to results from the REBELS survey, which targeted rest-UV bright, massive galaxies at $z=6.5-8.6$ \citep{Bouwens2022, Inami2022}, and the higher-spatial-resolution dust continuum follow-up of a subsample of these galaxies, known as the REBELS-HR sample (Phillips et al. in prep.).
We also compared to offsets measured in the ALPINE main-sequence galaxies at $z=4-6$ \citep{Killi2024} and the subsample of these galaxies from the CRISTAL survey that have higher-spatial-resolution observations \citep{Mitsuhashi2023b}.
These galaxies are rest-UV-bright, massive systems, and a significant fraction of them are known to host substantial dust reservoirs.

As noted in Fig.~\ref{fig:offset_size_comparison_sims}, the {\sc FIRE} simulations can reproduce the range of offset sizes seen in observations. 
In Fig.~\ref{fig:ALPINE_selection_plot}, we show the distribution of the observed offsets for all the {\sc FIRE} snapshots at the redshift ranges of REBELS ($z=6.5-8.6$) and ALPINE ($z=4-6$, although the {\sc FIRE} high-redshift suite only reaches $z=5$).
To quantify the selection biases, we applied the REBELS ($-23\leq M_{\rm UV}\leq-21.3$) and ALPINE ($M_{\rm UV}<-20.2$) rest-UV magnitude selection criteria to the {\sc FIRE} snapshots. 
In both cases, the median offsets of the selected galaxies are larger than the parent sample of FIRE galaxies at the corresponding redshifts, particularly for the brighter selection criteria of the REBELS survey. 
We did not apply FIR detection limits to the simulations since the predicted FIR fluxes are particularly sensitive to assumptions about the dust emission model; notably, our simulations assume a dust-to-metal ratio and lack CMB heating of the dust. 
However, when we test applying a detection limit on the total FIR flux of the {\sc FIRE} REBELS-like sample of $\simeq50~\mu$Jy, the number of snapshots meeting the criteria reduces, and their median offset size is further biased towards higher offsets, matching more closely the REBELS-HR results.

For comparison, we plot the distribution of offsets from the REBELS galaxies \citep{Inami2022} and the REBELS-HR sample (see Appendix~\ref{appendix:REBELS-HR_offsets} and Phillips et al. in prep.).
We also plot the results from ALPINE \citep{Killi2024} and CRISTAL \citep{Mitsuhashi2023b}. 
The observed and simulated offset distributions generally show good agreement, particularly for REBELS, suggesting that {\sc FIRE} can reproduce both the prevalence and sizes of UV-FIR offsets in these rest-UV-selected galaxies.
However, the observations do not extend to the largest offsets seen in the simulations.  
This is likely linked to the smaller sample size of the observations.
The high-offset tail ($>0.75$~arcsec) in the original REBELS data from \cite{Inami2022} should be treated with caution since the two highest offsets in these observations exhibit double-peaked emission with a fainter component closer to the UV-detected galaxy.
There is, therefore, some uncertainty as to whether the stronger peaks are associated with the galaxy or a separate highly-obscured source that is not detected in the rest-UV.
Deeper ALMA observations and rest-UV imaging, in addition to larger samples, are needed to determine whether observed offsets truly extend to values $>1''$.  
We also note that, although we assumed a representative ALMA beam FWHM for measuring the UV-FIR peak-to-peak offsets in our simulations, the observations have a range of beam sizes.  This variation in beam size can slightly affect the measured position of the peak flux (see also Appendix~\ref{appendix:REBELS-HR_offsets}).

\begin{figure}
    \centering
    \includegraphics[width=\columnwidth]{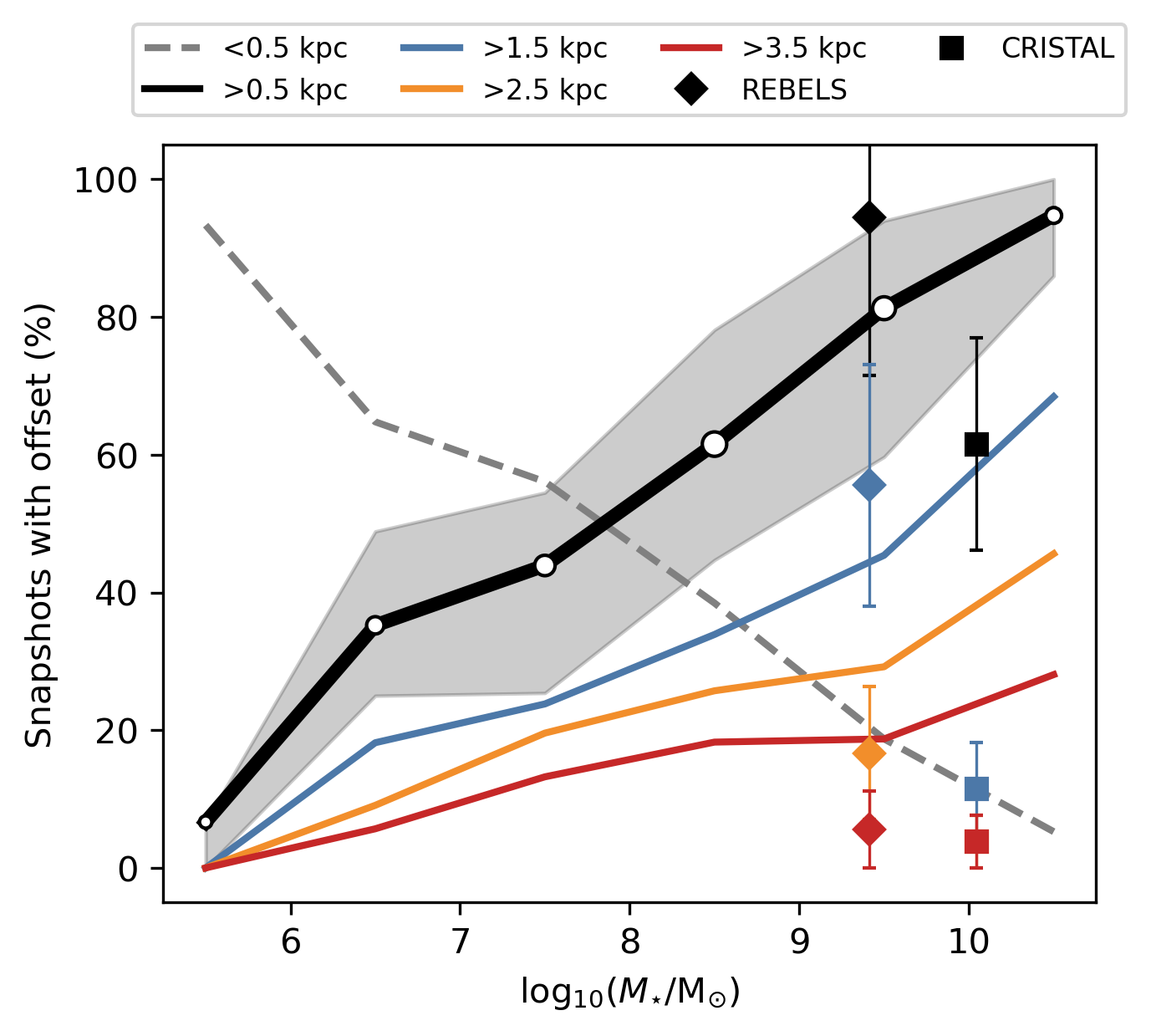}
    \caption{
    Percentage of snapshots across all 26 {\sc FIRE} haloes exhibiting UV-FIR \emph{JWST}-ALMA peak-to-peak spatial offsets above different size thresholds as a function of stellar mass. We split the snapshots into those with offsets $>0.5$~kpc (black), $>1.5$~kpc (blue), $>2.5$~kpc (orange), and $>3.5$~kpc (red).
    The fraction of snapshots with UV-FIR offsets increases with stellar mass.
    The marker size on the black line is proportional to the number of snapshots within each stellar mass bin. 
    The shaded region denotes the range due to sightline dependence, calculated using the $16^{\rm th}-84^{\rm th}$ percentile offsets for all snapshots in the given stellar mass bin. 
    The fraction of galaxies with UV-FIR offsets within the REBELS \citep[diamonds;][]{Inami2022} and CRISTAL \citep[squares;][]{Mitsuhashi2023b} surveys are plotted, with the marker colours corresponding to the offset threshold.  The error bars indicate the Poisson uncertainties according to the number of galaxies associated with each data point.
    }
    \label{fig:percentage_offset_vs_mass}
\end{figure}

\begin{figure*}
    \centering
    \includegraphics[width=\linewidth]{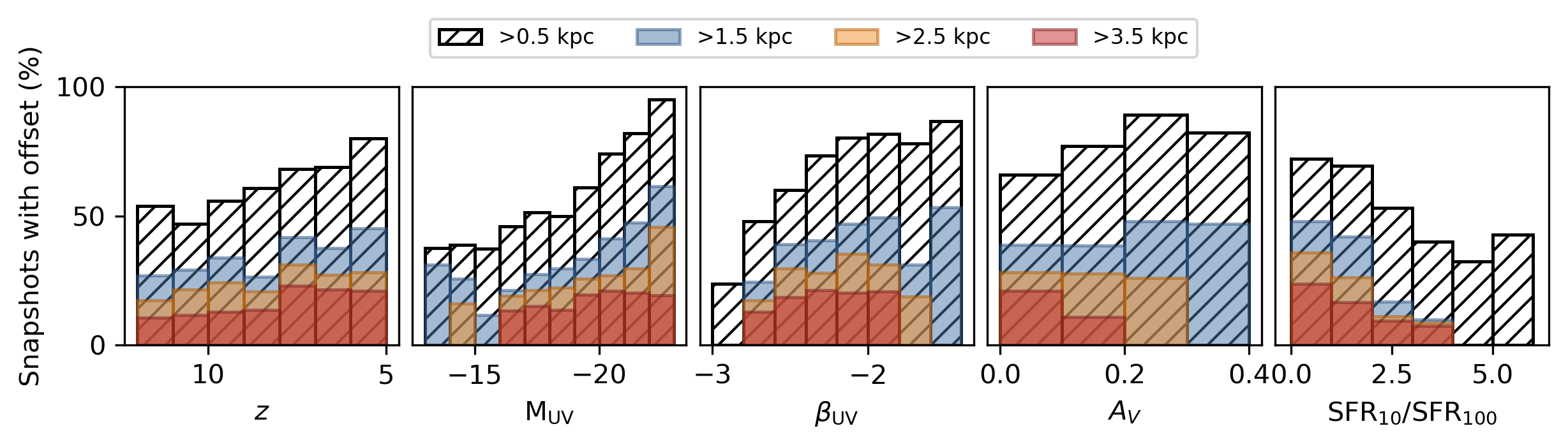}
    \caption{Histograms showing the percentage of snapshots in each physical property bin with a median offset above the thresholds $>0.5$~kpc (hatched), $>1.5$~kpc (blue), $>2.5$~kpc (orange), and $>3.5$~kpc (red).
    From left to right, the panels show redshift ($z$), rest-frame UV magnitude ($M_{\rm UV}$), rest-frame UV-slope ($\beta_{\rm UV}$), V-band attenuation ($A_{V}$), and the ratio of star formation rates averaged over the previous 10 and 100 Myr (SFR$_{10}$/SFR$_{100}$).
    UV-FIR offsets are more common in galaxies at lower redshift, that are brighter, that have redder UV-slopes, that are more attenuated, and that are in a less bursty stage of their star formation history.
    }
    \label{fig:offset_hists_vs_prop}
\end{figure*}

\subsection{Prevalence of offsets}
\label{sec:offset_vs_props}
Having identified the trend between UV-FIR offset size and stellar mass in Fig.~\ref{fig:offset_size_comparison_sims}, we next investigated the prevalence of offsets as a function of stellar mass and other galaxy properties.  
In Fig.~\ref{fig:percentage_offset_vs_mass}, we show the fraction of snapshots exhibiting \emph{JWST}-ALMA UV-FIR peak-to-peak spatial offsets as a function of stellar mass.
The percentage of snapshots with an offset of at least $0.5$~kpc increases dramatically from $<10$ per cent at $5<\log_{10}(M_{\star}/{\rm M}_{\odot})\leq6$ to around $50$ per cent by  $\log_{10}(M_{\star}/{\rm M}_{\odot})\simeq8$ and almost 100 per cent by $10<\log_{10}(M_{\star}/{\rm M}_{\odot})\leq11$. 
We see similar trends for all offset size thresholds. 
This correlation with stellar mass shows no strong redshift dependence, other than the fact that lower stellar mass snapshots preferentially reside at higher redshifts (see Appendix~\ref{appendix:offsets_vs_z_Mdust}).
Our results in Fig.~\ref{fig:percentage_offset_vs_mass} also show broad agreement with the fraction of galaxies from the REBELS \citep{Inami2022} and CRISTAL \citep{Mitsuhashi2023b} surveys that exhibit offsets of the given sizes, although the number counts in these samples are small, resulting in large uncertainties.  

Stellar mass is not the only property that correlates with the occurrence of offsets.
In Fig.~\ref{fig:offset_hists_vs_prop} we show the fraction of snapshots exhibiting UV-FIR spatial offsets as a function of redshift ($z$), {\muv}, rest-UV slope ($\beta_{\rm UV}$), V-band attenuation magnitude ($A_{\rm V}$), and the ratio SFR$_{10}$/SFR$_{100}$, which is a proxy for star-formation rate burstiness.
We see that offsets are more prevalent at lower redshifts, in galaxies that are brighter, redder, and more dust-attenuated, and during phases when the SFR in the past $10$~Myr is lower than the $100$~Myr average.

We note that the trends presented in Fig.~\ref{fig:percentage_offset_vs_mass}  and Fig.~\ref{fig:offset_hists_vs_prop} are not independent since these properties are strongly physically linked.  
At lower redshifts, galaxies tend to be more massive, more dust-rich, and exhibit increasingly complex dust-star geometries.
Similarly, more evolved galaxies tend to exhibit redder rest-UV slopes since the average stellar age is older and they are more dust-rich.
More massive galaxies are also typically brighter despite being more heavily obscured.  
The well-studied {\mstar}-$A_V$ relation further reflects these connections \citep[e.g.][]{McLure2018, Fisher2025}.  

Of all the physical properties we investigated, stellar mass shows the clearest trend with the occurrence of offsets. 
To quantify the relative predictive power of these properties, we trained a Random Forest classifier, which combines multiple decision trees to predict whether a snapshot will exhibit an offset based on its physical properties.  We found that stellar mass has the highest feature importance (0.200), although it is closely followed by SFR$_{10}$/SFR$_{100}$ (0.187), $M_{\rm UV}$ (0.175), and $\beta_{\rm UV}$ (0.171), while $A_{\rm V}$ (0.149) and redshift (0.118) contribute less.  This implies that stellar mass has the greatest predictive power for the occurrence of UV-FIR spatial offsets, although its importance is only modestly higher than the other properties, pointing to the underlying physical connections between the parameters.

The trend with SFR$_{10}$/SFR$_{100}$ is particularly interesting.  This could reflect the fact that more massive galaxies tend to have less bursty SFHs, but it could also suggest that the evolutionary phase of the galaxy is important.  For example, after a burst of star formation, offsets may become enhanced, but only after the stellar feedback processes have had sufficient time to redistribute the dust away from star-forming regions.  
This motivated us to further investigate the phase dependence of UV-FIR offsets by measuring the lag times between SFRs and offsets in Section~\ref{sec:lag_times}.

\subsection{The mass-dependent physical origin of offsets}
\label{sec:physical_origin_offsets}

While the trends presented in Section~\ref{sec:offset_vs_props} show the properties of the galaxies that are most likely to exhibit UV-FIR spatial offsets, they do not reveal what physical mechanisms produce them.   
Specifically, correlations with galaxy properties alone cannot distinguish between the two main physical scenarios that produce UV-FIR offsets: the rest-UV and dust continuum emission arising from physically distinct regions, or differential dust obscuration that obscures the rest-UV emission, making the two tracers appear offset despite originating from the same underlying star-forming regions.  
Our simulations provide a unique opportunity to disentangle these scenarios because, unlike observations, they allow us to access both the attenuated and intrinsic (unattenuated) rest-UV emission maps.  

In this section, we distinguish between two types of UV-FIR spatial offsets.
We define "intrinsic" offsets as those arising due to the rest-UV and dust continuum emission regions being physically separated.  
We measured these by calculating the offset between the \textit{unattenuated} rest-UV and the dust continuum emission maps.
The unattenuated maps show us the intrinsic spatial distribution of the rest-UV emission from stars prior to the effects of dust attenuation. 
These intrinsic offsets could be a result of several physical processes, including stellar feedback redistributing or clearing gas and dust around star-forming regions, mergers, spatial variations in dust temperature, or clumpy star formation. 
Secondly, we define dust-obscuration-driven offsets as those arising from differential dust obscuration of the rest-UV emission regions.  
These were measured by calculating the offset between the attenuated and unattenuated rest-UV emission maps.  
This approach isolates the effect of dust attenuation on the observed rest-UV emission morphology.

\begin{figure}
    \centering
    \includegraphics[width=\columnwidth]{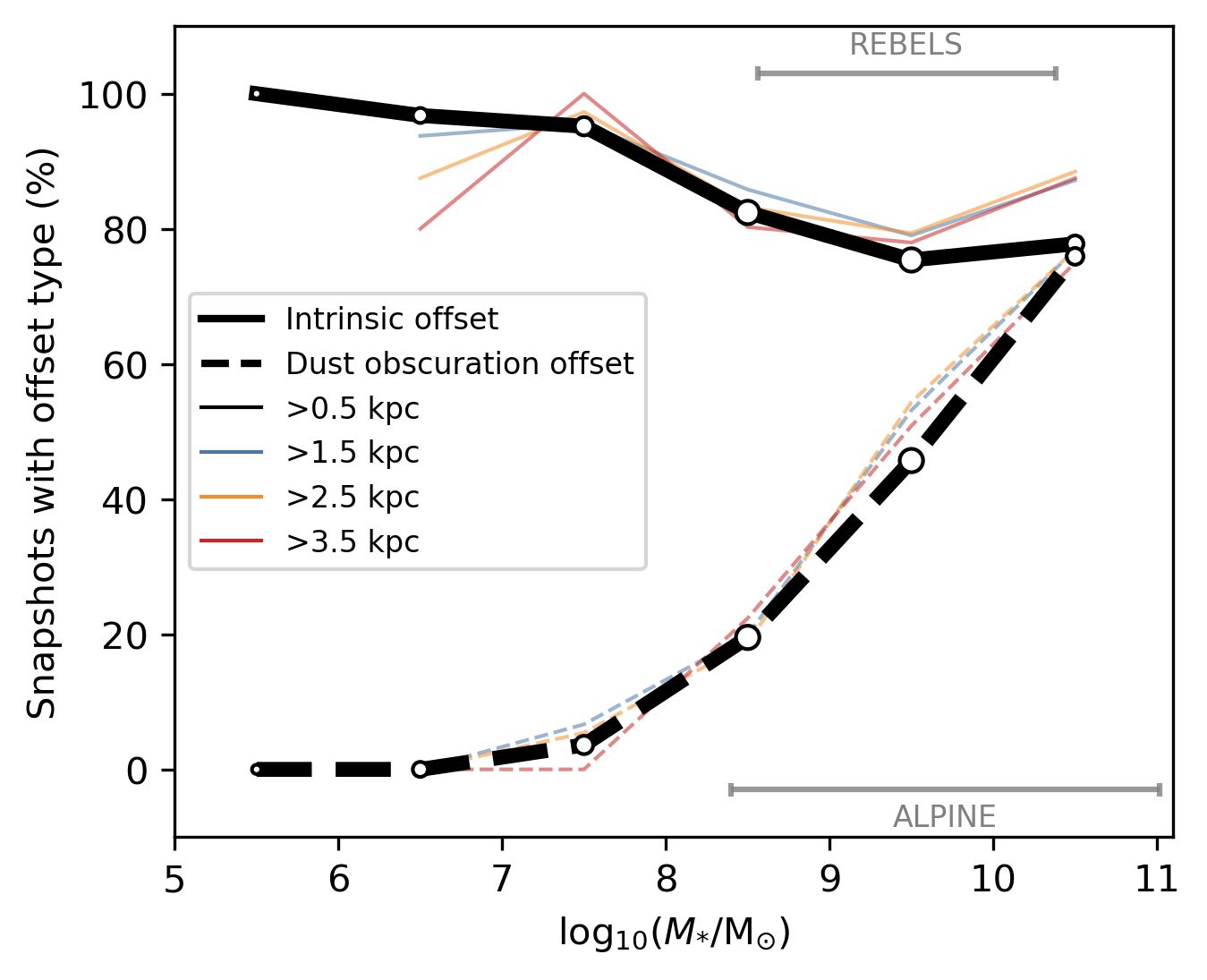}
    \caption{
    Fraction of snapshots with a median (across lines of sight) observed \emph{JWST}-ALMA peak-to-peak UV-FIR spatial offset ($>0.5$~kpc, black) that also have an intrinsic offset (solid line) or dust obscuration-driven offset (dashed line) of at least $0.5$~kpc as a function of stellar mass. 
    At lower stellar masses, the observed offsets are dominated by intrinsic offsets, while dust-obscuration-driven offsets are rare.
    Obscuration-driven offsets become increasingly prevalent as stellar mass increases, being present in approximately 50 per cent of snapshots by $\log_{10}(M_{\star}/{\rm M_{\odot}})\simeq9.5$ and 76 per cent of snapshots by $\log_{10}(M_{\star}/{\rm M_{\odot}})\simeq10.5$. Intrinsic offsets, while slightly decreasing in occurrence with increasing stellar mass, are at least as common as obscuration-driven offsets over the complete stellar mass range probed in this work.
    We also indicate the stellar mass ranges of the REBELS and ALPINE galaxies.
    }
    \label{fig:percentage_offset_int_vs_obs}
\end{figure}

\begin{figure}
    \centering
    \includegraphics[width=\columnwidth]{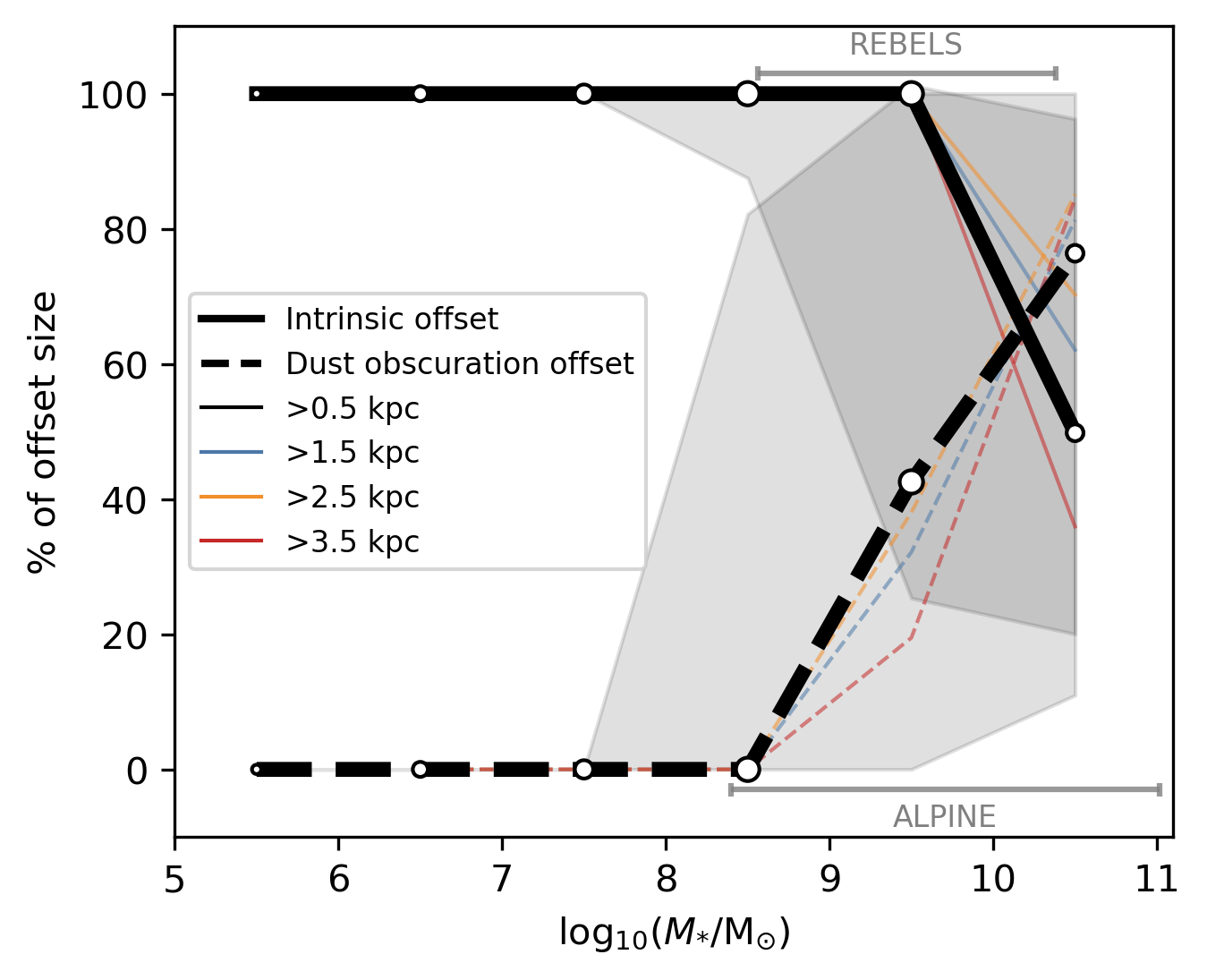}
    \caption{
    Maximum percentage of the total observed \emph{JWST}-ALMA peak-to-peak UV-FIR spatial offset size that can be attributed to intrinsic (solid line) and dust-obscuration-driven (dashed line) offsets as a function of stellar mass for snapshots with observed offsets.
    Below $\log_{10}(M_{\star}/{\rm M}_{\odot})\simeq8$, the observed offsets are almost entirely explained by intrinsic offsets. 
    At $\log_{10}(M_{\star}/{\rm M}_{\odot})~\gtrsim~8$, the contribution of dust-obscuration-driven offsets increases with stellar mass, accounting for on average 50 per cent of the observed offset size by $\log_{10}(M_{\star}/{\rm M}_{\odot})\simeq9.5$ and 80 per cent by $\log_{10}(M_{\star}/{\rm M}_{\odot})=10.5$.
    The shaded regions show the $16^{\rm th}-84^{\rm th}$ percentile range in each mass bin, showing that the relative contributions of the two mechanisms vary significantly between galaxies at high stellar masses. 
    The intrinsic and dust-obscuration-driven contributions can sum to $>100$ per cent because offsets are vector quantities. 
    We also indicate the stellar mass range of the REBELS and ALPINE galaxies.
    }
    \label{fig:percentage_offset_size_int_vs_obs}
\end{figure}

\begin{figure*}
    \centering
    \includegraphics[width=0.8\linewidth]{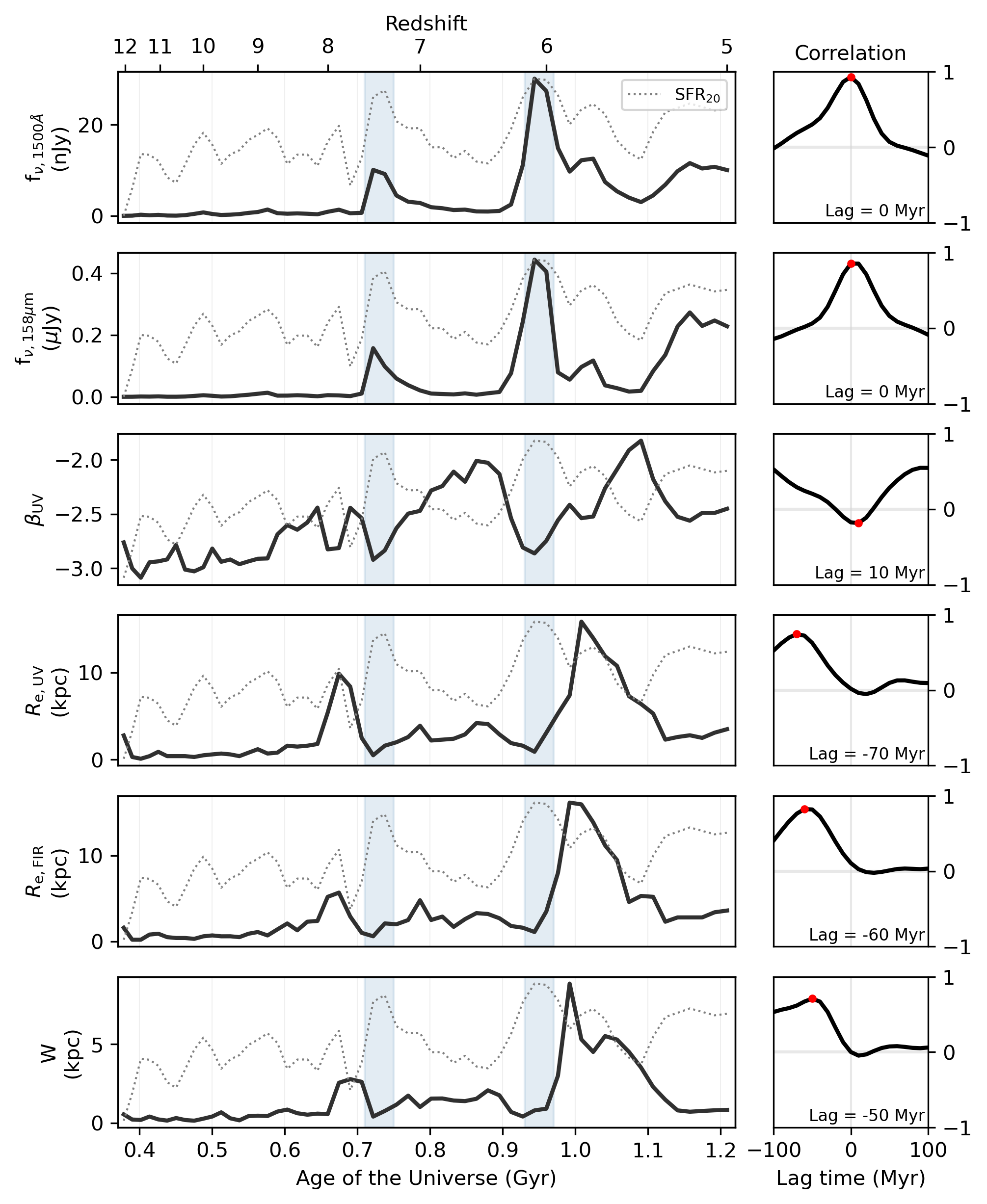}
    \caption{One-dimensional cross-correlations for a representative lower mass halo, z5m11a, which reaches $\log_{10}(M_{\star}/{\rm M}_{\odot})=7.54 (8.13)$ at $z=7 (5)$.
    The left panels show the temporal evolution of SFR$_{20}$ (grey dotted line) and the galaxy property (black).
    From top to bottom, the properties are the rest-UV flux ($f_{\nu, 1500\text{\AA}}$), rest-frame FIR flux ($f_{\nu, 158 \mu\rm m}$), rest-frame UV slope ($\beta_{\rm UV}$), UV and FIR half-light radii ($R_{\rm e, UV}$ and $R_{\rm e, FIR}$), and the observed offset measured with the Wasserstein metric ($W$).
    The right panels show the Pearson correlation coefficient as a function of lag time.
    The red dots indicate the lag time at which the correlation reaches its maximum (or minimum in the case of $\beta_{\rm UV}$ since it anti-correlates with SFR).  
    The rest-frame UV and FIR fluxes and $\beta_{\rm UV}$ all have small lag times, indicating that they respond rapidly to recent star formation.
    However, the half-light radii and UV-FIR offset respond after a delay of around $50-70$~Myr, consistent with feedback from supernovae driving the intrinsic UV-FIR offsets in lower-mass galaxies.
    The blue vertical bands indicate two star-formation bursts.
    }
    \label{fig:1D_CC}
\end{figure*}

In Fig.~\ref{fig:percentage_offset_int_vs_obs}, we show the prevalence of these two types of offsets as a function of stellar mass.
We plot the fraction of snapshots that have an observed offset $>0.5$~kpc that also exhibit an intrinsic (solid line) and/or dust-obscuration-driven (dashed line) offset greater than $0.5$~kpc as a function of stellar mass.
We see a clear difference between these two mechanisms.
At stellar masses $\log_{10}(M_{\star}/{\rm M}_{\odot})\lesssim8$, offsets $>0.5$~kpc driven by dust obscuration are extremely uncommon, and a large fraction of these offsets are caused by intrinsic offsets.  
As stellar mass increases, the percentage of these offset snapshots with dust-obscuration-driven offsets significantly increases, reaching $\simeq80$ per cent by $\log_{10}(M_{\star}/{\rm M}_{\odot})\simeq10.5$.
The fraction of snapshots with intrinsic offsets slightly falls with increasing stellar mass, but these intrinsic offsets remain on average at least as common as obscuration-driven offsets even in our most massive systems up to $\log_{10}(M_{\star}/{\rm M}_{\odot})\simeq10.5$.
The trends are similar for all offset size thresholds. 

These trends can be explained by lower mass galaxies, which are preferentially found at the higher redshift end of our sample, having smaller dust reservoirs (see Fig.~\ref{fig:all_prop_vs_time}) and lower dust column densities that are insufficient to cause significant attenuation of the rest-UV light (see also Appendix~\ref{appendix:offsets_vs_z_Mdust} where these trends are shown as a function of dust mass).
Thus, dust attenuation has little impact on the rest-UV emission morphology of galaxies with stellar mass $\log_{10}(M_{\star}/{\rm M}_{\odot})\lesssim8$, and the offsets in these galaxies are dominated by intrinsic differences between the stellar and dust spatial distributions. 
The greater stochasticity of star formation in these galaxies may also be expected to redistribute gas and dust away from the star-forming regions, making intrinsic offsets more likely (we discuss the possibility that stellar feedback drives intrinsic offsets in more detail in Section~\ref{sec:discussion_intrinsic_offsets}).
Differential dust attenuation only becomes sufficiently significant to start producing dust-obscuration-driven offsets at $\log_{10}(M_{\star}/{\rm M}_{\odot})\gtrsim8$, with these offsets occuring in approximately 50 per cent of snapshots by $\log_{10}(M_{\star}/{\rm M}_{\odot})\simeq9.5$.
The persistence of intrinsic offsets even at  $\log_{10}(M_{\star}/{\rm M}_{\odot})\gtrsim9.5$ suggests that dust attenuation is not the only origin of UV-FIR spatial offsets, but is an increasingly important contribution in systems with higher dust contents.
Slightly extrapolating our trends suggests a crossover stellar mass around $\log_{10}(M_{\star}/{\rm M}_{\odot})\simeq10.5$, above which dust obscuration-driven offsets become more common than intrinsic offsets.

In Fig.~\ref{fig:percentage_offset_size_int_vs_obs}, we show the maximum fractional contribution of the intrinsic and dust-obscuration-driven mechanisms to the total observed offset size for systems with observed offsets $>0.5$~kpc in black.
The intrinsic contribution was measured from the offset between the intrinsic rest-UV and FIR images, while the dust-obscuration contribution was measured from the offset between the intrinsic and observed rest-UV images, with both being divided by the offset between the observed rest-UV and FIR images. 
For each snapshot, we took the average fractional contribution of each offset type across all lines of sight before binning by stellar mass.
We note that these fractional contributions do not necessarily sum to 100 per cent since offsets are vector quantities and may not be aligned.
At low stellar mass, the observed offset sizes can be fully explained by the intrinsic component, with negligible contribution from dust-obscuration-driven offsets.  
As stellar mass increases, the average fractional contribution from dust-obscuration offsets increases, while the average contribution from intrinsic offsets decreases.  
However, intrinsic offsets continue to make a substantial contribution across all stellar masses, indicating that differential dust attenuation alone is insufficient to explain all the observed offsets.
We also note a crossover mass of around $\log_{10}(M_{\star}/{\rm M}_{\odot})\simeq10$, above which, on average, the dust-obscuration-driven offset becomes the dominant origin of the observed offset size.

\subsection{Offsets depend on evolutionary phase}
\label{sec:lag_times}
\begin{table*}
    \centering
    \begin{tabular}{c|c|c|c}
        \hline
         Property &  Median Lag vs SFR$_{20}$ & $\log_{10}(M_{\star}[z=9]/{\rm M_{\odot}})<8.5$
         &$\log_{10}(M_{\star}[z=9]/{\rm M_{\odot}})\geq8.5$\\
         & (Myr) & (Myr)& (Myr)\\
         \hline
         \hline
         Rest-frame UV flux, $f_{1500 \text{\AA}}$ & $0 ^{+0.0}_{-10} $ & $0^{+0.0}_{-10}$ & $-10^{+10}_{-0.0}$\\[1ex]
         Rest-frame FIR flux, $f_{\rm 158 \mu m}$ & $0 ^{+0}_{-0}  $ & $0^{+10}_{-0.0}$ & $0^{+0.0}_{-0.0}$ \\[1ex]
         Rest-frame UV slope, $\beta_{\rm UV}$ & $10 ^{+7.2}_{-17.2}  $ & $0^{+10}_{-3.6}$ & $15^{+20.6}_{-15.4}$\\[1ex]
         UV half-light radius, $R_{\rm e, UV}$ & $-40 ^{+96.4}_{-23.2}  $ & $-40^{+110}_{-41.6}$ & $-40^{+48}_{-14}$\\[1ex]
         FIR half-light radius, $R_{\rm e, FIR}$ & $-40 ^{+10}_{-20}  $ & $-40^{+100}_{-20.8}$ & $-30^{+0.0}_{-20.8}$\\[1ex]
         Observed Wasserstein offset, $W$ & $-45 ^{+35}_{-15}  $ & $-50^{+102}_{-20.8}$ & $-40^{+20}_{-21.6}$\\[1ex]
         Intrinsic Wasserstein offset, $W_{\rm int}$ & $-30 ^{+20}_{-20}$ & $-40^{+35.6}_{-20.8}$ & $-30^{+10.8}_{-20.8}$ \\[1ex]
         Dust-obscuration Wasserstein offset, $W_{\rm dust}$ & $20^{+30}_{-10}$ & $20^{+31.6}_{-102}$ & $20^{+0.8}_{-10}$\\[1ex]
         \hline
    \end{tabular}
    \caption{
    Median lag times measured from the one-dimensional cross-correlations between SFR$_{20}$ and other galaxy properties across all 26 {\sc FIRE} haloes.  These properties are the rest-UV flux ($f_{\nu, 1500 \text{\AA}}$), rest-frame FIR flux ($f_{\nu, 158 \mu{\rm m}}$), rest-frame UV slope ($\beta_{\rm UV}$), UV and FIR half-light radii ($R_{\rm e, UV}$ and $R_{\rm e, FIR}$), and the offset measured with the Wasserstein metric ($W$).
    We also show the lag time between the intrinsic offsets and dust obscuration-driven offsets and SFR$_{20}$.
    In the right two columns, we calculate the median lag times after splitting the sample by stellar mass.
    The fluxes and $\beta_{\rm UV}$ respond almost immediately to changes in recent star formation, whereas the half-light radii and observed and intrinsic offsets exhibit delayed responses, with characteristic lag times of $\simeq40$~Myr. 
    In contrast, dust-obscuration-driven offsets precede changes in recent star formation by $\simeq20$~Myr.
    }
    \label{tab:median_lags}
\end{table*}
Having established the mass-dependent physical mechanism responsible for UV-FIR offsets, we next investigated how offsets vary with evolutionary phase to gain further insight into the underlying processes driving them.
As shown in Fig.~\ref{fig:all_prop_vs_time}, the SFRs of the {\sc FIRE} galaxies are highly variable, consistent with what is inferred for real galaxies at high redshift \citep[e.g.][]{Endsley2025, Perry2025, Stark2026}.
This variability affects the observability and inferred physical properties of the galaxies \citep{Sun2023}.

We tracked the evolutionary phase using the star formation rate averaged over $20$~Myr (SFR$_{20}$).
Fig.~\ref{fig:1D_CC} shows the temporal evolution of SFR$_{20}$ (grey lines) compared to other galaxy properties (black lines) for the low-mass halo z5m11a.  
In the right panels, we show the Pearson correlation coefficient as a function of lag time.
The Pearson correlation coefficient was recalculated after shifting one time series relative to the other in steps of 10~Myr, following the method presented in \cite{Liu2026}.  
Before calculating the correlation, both time series were resampled onto a common time grid of spacing $10$~Myr, slightly finer than the original snapshot spacing that ranges between $11.7-17.2$~Myr. 
The peak of this correlation function indicates the lag time at which the two properties are most strongly correlated, with negative lag times indicating that the galaxy property changes in response to the star-formation rate variation.

We adopted SFR$_{20}$ as our reference SFR, as it is sensitive to recent variations in star formation while averaging over very short-timescale fluctuations.
SFR$_{20}$ consistently exhibits approximately zero lag time relative to the rest-UV and FIR fluxes (see Table~\ref{tab:median_lags}), from which galaxy SFRs are typically inferred in observations \citep[e.g.][]{Madau2014}. 
Across all our haloes, the correlation is strongest between rest-UV/FIR fluxes and SFRs averaged over timescales between 20 and 60 Myr.
The more massive haloes tended to show stronger correlations with the SFR averaged over longer timescales, consistent with their star formation being less stochastic.
No halo showed its strongest flux-SFR correlation when using SFR$_{100}$, consistent with recent simulations and observational studies that have shown the rest-frame UV flux is sensitive to fluctuations in SFR on shorter timescales \citep[e.g.][]{FloresVelazquez2021, Pallottini2022, McClymont2025, Fisher2026}.
We note that for the lower-mass sources in our sample, such as z5m11a shown in Fig.~\ref{fig:1D_CC}, the 158~$\mu$m flux falls well below current ALMA detection limits \citep[typically around $\sim50~\mu$Jy in surveys such as REBELS;][]{Inami2022}.

We then investigated the physical processes driving UV-FIR offsets by performing one-dimensional cross-correlations between SFR$_{20}$ and a range of galaxy properties.
Table~\ref{tab:median_lags} presents the median lag times for each property across all haloes.
These lag times allow us to identify the characteristic timescales over which different galaxy properties respond to recent star formation, demonstrating that evolutionary phase is an important factor in the occurrence and nature of offsets.

The rest-frame UV slope, $\beta_{\rm UV}$, is anti-correlated with SFR, with galaxies becoming bluer during periods of enhanced star formation, consistent with the emission becoming more dominated by young massive stars.
Despite the clear visual trend, the minimum Pearson correlation coefficient is quite weak, suggesting that the relationship is not purely linear, likely because $\beta_{\rm UV}$ is also influenced by other factors such as dust reddening and stellar population age \citep[e.g.][]{Bouwens2009b, Bouwens2012, Bouwens2014, Finkelstein2012, Reddy2018b, Cullen2024}.  

In contrast, the lower three panels of Fig.~\ref{fig:1D_CC} show that the rest-UV and FIR half-light radii and the UV-FIR spatial offset are all strongly correlated at lag times of 50 to 70 Myr, indicating a delayed response to changes in the star formation rate.
Table~\ref{tab:median_lags} shows that the median lag times for these three properties across all our haloes are around $40$~Myr.
However, we see in Table~\ref{tab:median_lags} that the lag times for intrinsic and dust-driven offsets exhibit very different behaviour, with intrinsic offsets lagging recent star formation by $30-40$~Myr and dust-obscuration offsets preceding star formation by $20$~Myr.  This is related to the different physical processes responsible for each offset type and will be discussed further in Sections~\ref{sec:discussion_intrinsic_offsets} and \ref{sec:discussion_dust_offsets}.

\section{Discussion}
\label{sec:discussion} 
We have shown that {\sc FIRE} naturally reproduces the range of UV-FIR offset sizes observed in high-redshift galaxies and that offset prevalence increases with stellar mass.
As shown in Fig.~\ref{fig:percentage_offset_int_vs_obs} and Fig.~\ref{fig:percentage_offset_size_int_vs_obs}, below $\log_{10}(M_{\star}/{\rm M}_{\odot})\simeq8$, observed offsets are almost entirely driven by intrinsic offsets.
Above $\log_{10}(M_{\star}/{\rm M}_{\odot})\simeq8$, the contribution of dust-obscuration-driven offsets increases with stellar mass, accounting for on average 80 per cent of the observed offset size by $\log_{10}(M_{\star}/{\rm M}_{\odot})=10$.
In addition to this stellar mass dependence, we have also demonstrated that the occurrence of offsets depends on the evolutionary phase of the galaxy.
Intrinsic offsets lag recent SFR by $\simeq40$~Myr, whereas dust-obscuration-driven offsets precede it by $\simeq20$~Myr.
In this section, we discuss the physical implications of this phase dependence.
We also compare our results to other simulation and observational studies. 
Finally, we investigate how observable galaxy properties can be used to distinguish between intrinsic and dust-obscuration-driven offsets, providing a framework for observers to interpret the physical origins of offsets in high-redshift observations.

\subsection{Stellar feedback drives intrinsic UV-FIR offsets}
\label{sec:discussion_intrinsic_offsets}
In Section~\ref{sec:physical_origin_offsets}, we showed that the physical origin of UV-FIR spatial offsets depends on stellar mass, with intrinsic offsets dominating at low stellar mass and dust-obscuration-driven offsets becoming increasingly important above \lmstar$\simeq8$.  
In the lag time analysis presented in Section~\ref{sec:lag_times}, we found that the intrinsic UV-FIR spatial offsets and half-light radii responded to star formation activity with a characteristic timescale of around $40$~Myr, providing evidence that stellar feedback drives these intrinsic offsets.  
Following a burst of star formation, stellar feedback redistributes gas and dust away from the central star-forming regions on timescales of tens of Myrs.
Consequently, the spatial extent of the dust continuum emission inevitably increases.  
The increase in the rest-UV radius may be a result of stars being formed in gas that has been redistributed over a larger area or the presence of mergers \citep[e.g.][]{El-Badry2016}.
Alternatively, the clearing of dust may result in stars that were previously obscured becoming visible.
In the lower-mass sources, the intrinsic half-light radius closely matches the observed half-light radius in the rest-UV, suggesting that the former two scenarios are more likely.
The lag timescales we find between the intrinsic offsets and star-formation rate are comparable to the timescales of energy and momentum injection from core-collapse supernovae in {\sc FIRE} \citep{Hopkins2014, Hopkins2018, Hopkins2022}.  
In the {\sc FIRE} simulations, the feedback from core-collapse supernovae is found to remain significant for up to $\sim40$~Myr after a burst of star formation, while the subsequent generation and propagation of galactic winds can occur on longer timescales \citep{Muratov2015, Angles-Alcazar2017, Pandya2021}.
For some haloes, the lag times are slightly longer than $40$~Myr, which may indicate that the intrinsic offsets are not only the result of the initial energy and momentum injection from supernovae, but also the subsequent propagation of galactic winds.
This conclusion is also supported by visual inspection of consecutive snapshots, like those shown in Fig.~\ref{fig:offset_methods}, where the dust geometry is consistent with it being blown out of a region by feedback. 
The distributions of lag times for the UV/FIR half-light radii and observed $W$ offsets in Table~\ref{tab:median_lags} are broader than for the fluxes, perhaps reflecting variations in the strength of stellar feedback between haloes.
Indeed, we did see indications that the size of intrinsic offsets may be related to the magnitude of the preceding burst of star formation.
We found a weak correlation of the lag time between the intrinsic offsets and SFR$_{20}$ with stellar mass and sSFR, such that more massive galaxies with higher sSFRs exhibit marginally shorter lag times (see Table~\ref{tab:median_lags}), indicative of stronger stellar feedback and a more rapid response in the spatial distribution of gas and dust.

Together with our previous results, these findings demonstrate that UV-FIR offsets depend not only on stellar mass, but also on the evolutionary phase of the galaxy. 
Intrinsic UV-FIR offsets are transient features and are associated with recent bursts of star formation and the subsequent impacts of stellar feedback.
Because both rest-UV and FIR luminosities decline after bursts of star formation, the largest intrinsic offsets preferentially occur when galaxies are in fainter phases (for example, at ages $\simeq0.7$ and $\simeq1.0$~Gyr in Fig.~\ref{fig:1D_CC}) and are therefore likely to be more difficult to detect observationally, potentially introducing a bias against observing the largest UV-FIR offsets in sensitivity-limited observations.
This could potentially contribute to the lack of a high offset tail in the distribution of observed offsets compared to simulations in Fig.~\ref{fig:ALPINE_selection_plot}.

The spatial redistribution of dust by stellar feedback is not a new idea, with studies such as \cite{Faisst2017} invoking it to explain the scatter in the {\irxb} relation derived from observations of $z~>~5$ galaxies.
\cite{Faisst2017} argued that the scatter around the {\irxb} relation requires that dust geometries are not symmetrical, causing the rest-frame UV slope to depend on viewing angle.  
They proposed that young star formation regions become separated from their surrounding dust clouds on the timescales of the lifetimes of O/B stars \citep[$3-30$~Myr;][]{Ekstrom2012}, as a result of radiation pressure from young stars, in addition to turbulence in the ISM, which accelerates dust clouds away from the stars.  
Our work with {\sc FIRE} supports the idea that intrinsic offsets are driven by stellar feedback; however, it appears that a longer timescale feedback mechanism, namely galactic-scale winds driven by supernovae, is the dominant mechanism.

Our interpretation is also broadly consistent with the recent analysis of galaxies in THESAN-ZOOM by \cite{Garaldi2026}, who also suggests that stellar feedback can drive UV-FIR offsets.
They find that offsets evolve on the timescale of star-formation bursts, with galaxies undergoing short FIR-bright phases with a median duration of 20 Myr and longer UV-bright, dust-poor phases,  implying that feedback redistributes and/or destroys dust, thus changing the dust morphology. 
THESAN-ZOOM follows the formation, growth, and destruction of dust self-consistently throughout the simulations, which allows stellar feedback to directly modify the dust distribution.
This contrasts with our approach, where the dust distribution is assigned using a fixed dust-to-metal ratio and radiative transfer is performed in post-processing with {\sc SKIRT}.
The broad agreement between our results despite these different treatments of dust suggests that feedback-driven offsets are not unique to simulations with a live dust model.  
Our results add nuance to the picture presented in \cite{Garaldi2026} by demonstrating that the importance of stellar feedback is strongly dependent on stellar mass.
We similarly find that UV-FIR offsets depend on the evolutionary stage of a galaxy and evolve on the timescales characteristic of bursty star formation.
However, we show that this evolution is exclusively driven by stellar feedback only at lower stellar masses.

\begin{figure}
    \centering
    \includegraphics[width=\linewidth]{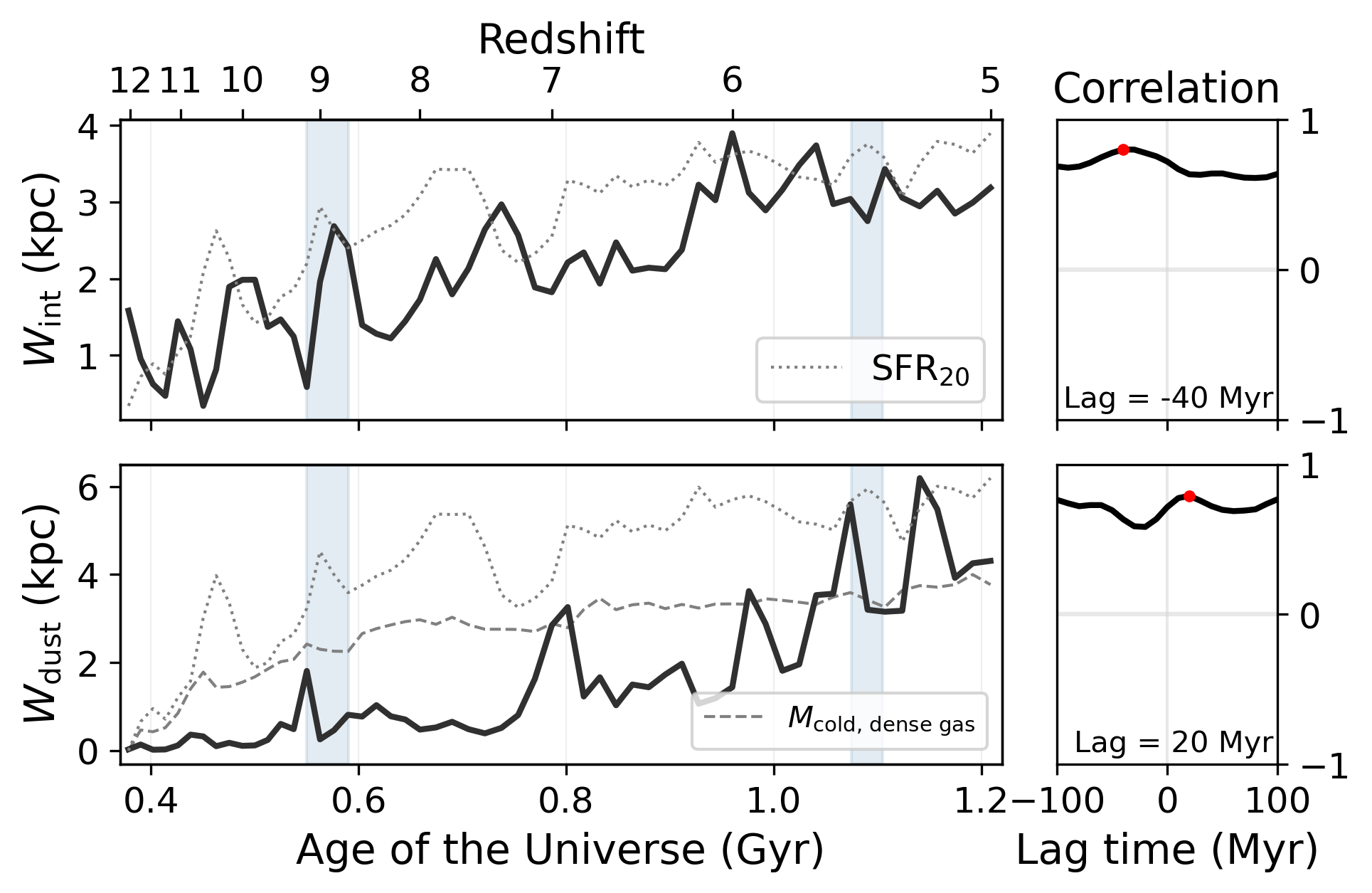}
    \caption{One-dimensional cross-correlations for a representative higher mass halo, z5m12b, which reaches $\log_{10}(M_{\star}/{\rm M}_{\odot})=9.64 (10.41)$ at $z=7 (5)$.
    The left panels show the temporal evolution of SFR$_{20}$ (grey dotted line) and the intrinsic UV-FIR spatial offset (top) or the dust-obscuration-driven spatial offset (bottom).
    The right panels show the Pearson correlation coefficient as a function of lag time.
    The red dots indicate the lag time at which the correlation reaches its maximum.
    These two offset mechanisms show different temporal behaviour.  Intrinsic offsets lag recent star formation, with a timescale consistent with energy and momentum injection from supernova feedback and the subsequent winds.  Obscuration-driven offsets peak before the peaks in the SFR and trace the build-up of cold, dense gas.
    }
    \label{fig:1D_CC_Wint_Wdust}
\end{figure}

\subsection{Dust-obscuration-driven offsets follow cold dense gas build-up}
\label{sec:discussion_dust_offsets}
Having established that stellar feedback is the dominant driver of UV-FIR offsets at \lmstar$\lesssim8$, we next considered the higher-mass regime, where dust-obscuration-driven offsets become increasingly important.
At \lmstar$\gtrsim8$, offsets also vary with evolutionary phase (see Fig.~\ref{fig:all_prop_vs_time}), but are driven by both intrinsic and dust obscuration mechanisms (Fig.~\ref{fig:percentage_offset_size_int_vs_obs}).  
The lag analysis presented in the previous section (Table~\ref{tab:median_lags}) shows that galaxies with \lmstar$\geq8.5$ exhibit similar delay times between observed offsets and bursts of star formation, implying that supernova feedback continues to influence the offsets.

However, as shown in Fig.~\ref{fig:1D_CC_Wint_Wdust} and Table~\ref{tab:median_lags}, the dust-obscuration-driven UV-FIR offsets exhibit very different temporal behaviour from the intrinsic offsets.  
Obscuration-driven offsets exhibit positive lag times, indicating that they peak, on average, $\simeq20$~Myr before peaks in SFR$_{20}$.   
In Fig.~\ref{fig:1D_CC_Wint_Wdust} we visually show that the temporal evolution of dust-obscuration-driven offsets seems to be closely related to the mass build-up of cool, dense gas in the halo. 
This can be understood physically, as the accumulation of dense, metal-rich gas increases the gas column density and thus the dust column density.
Since the dust was applied in post-processing in {\sc FIRE} and scales with the underlying gas metallicity distribution, this increase in gas mass and column density results in enhanced dust obscuration, which can cause a spatial shift in the observed UV emission.
The peaks in dust-obscuration-driven offsets therefore precede the star formation bursts, as the accumulated dense gas provides the fuel for the subsequent star formation.
In contrast to the intrinsic offsets, the lag times of the dust-obscuration-driven offsets showed little variation between sources, indicating little dependence on stellar mass, and no correlation with properties such as sSFR.
In the \lmstar$\geq8.5$ sources, the observed rest-UV emission lagged SFR$_{20}$, the intrinsic UV emission, and the FIR emission by $\simeq10$~Myr (see Table~\ref{tab:median_lags}).
This could be the impact of birth cloud dust, which dissipates on these timescales.
We also note that, in the higher-mass haloes, the cross-correlation functions (right panels of Fig.~\ref{fig:1D_CC} and Fig.~\ref{fig:1D_CC_Wint_Wdust}) frequently do not reach zero, which may reflect the higher levels of complexity in the temporal evolution of the massive systems.  
Rather than being driven by a single mechanism, our results suggest that UV-FIR offsets in this higher mass regime are the combined effects of stellar feedback and dust obscuration, with their relative importance systematically varying with stellar mass and evolutionary stage.

\subsection{The impact of mergers}
While a full treatment of the impact of mergers on our measured UV-FIR offsets is beyond the scope of this work, we briefly investigated the potential impact of mergers on our key results.
First, we used the ROCKSTAR catalogues \citep{Wetzel2025} to identify snapshots containing subhaloes greater than one third of the mass of the most massive halo.
We then excluded these snapshots from our analysis and found this had no significant effect on the trends presented in Fig.~\ref{fig:percentage_offset_int_vs_obs} and Fig.~\ref{fig:percentage_offset_size_int_vs_obs}.
Secondly, we used the projected maps of stellar mass to identify merging components.
We recalculated the offsets after masking any clumps that were not part of the brightest component.  
We then repeated the cross-correlation lag time analysis presented in Section~\ref{sec:lag_times} and found no significant changes in lag timescales.  
In fact, we found the strength of the peak correlation at the lag time was often increased and the scatter in lag times was slightly reduced owing to the removal of the complexity introduced by merging components.

\subsection{Comparison to other simulations}
\label{sec:discussion_other_sims}
Having investigated the physical origin of UV-FIR offsets in the {\sc FIRE} galaxies, we compared to results from other simulations.
In Fig.~\ref{fig:offset_size_comparison_sims} and Fig.~\ref{fig:percentage_offset_vs_mass} we showed that both the characteristic size and prevalence of UV-FIR offsets increase with stellar mass.
This can be explained by higher-mass galaxies typically having larger dust reservoirs and exhibiting increasingly complex morphologies, making dust-obscuration-driven offsets more likely \citep[e.g.][]{Popping2017}.
The increase in average offset size with stellar mass contrasts with the recent analysis of FLARES galaxies by \cite{Punyasheel2026}, who found no significant dependence of offset size on stellar mass, luminosity, or galaxy size. 
However, their sample spans a much narrower stellar mass range ($9 \lesssim \log_{10}(M_\star/M_\odot) \lesssim 11.5$), corresponding only to the upper end of the mass range we explore.  
This limited dynamic range makes any stellar-mass dependence harder to observe.
In contrast, the analysis of the THESAN-ZOOM simulations by \cite{Garaldi2026}, which probes a similar stellar mass range to our sample, recovers a weak dependence of offset size on stellar mass.  
However, we find a steeper correlation (Fig.~\ref{fig:offset_size_comparison_sims}).  
This may be a reflection of the different treatments of stellar feedback and dust physics between the simulations.
In {\sc FIRE}, we assign the dust distribution in post-processing, and it is therefore closely tied to the gas and metal content of the galaxies, whereas THESAN-ZOOM models the dust formation, growth, and destruction self-consistently, allowing stellar feedback to directly modify the abundance and distribution of dust.  
\cite{Garaldi2026} find that the spatial distribution of dust in their galaxies tends to be more compact than that of the gas.
It would therefore be interesting to investigate in future work how our results are affected by our assumption that dust traces the cold, dense gas by instead adopting an evolving dust model \citep[e.g.][]{Choban2026}.

In FLARES, \cite{Punyasheel2026} find that the galaxies in their sample (which all have stellar masses of $\log_{10}(M_{\star}/{\rm M}_{\odot})>9$) that have significant UV-FIR offsets tend to be enriched earlier and have higher stellar metallicities.
They also find that the galaxies with significant offsets have preferentially bluer rest-UV slopes, which they interpret as evidence for bursts of star formation producing dust-attenuated cores that shift the observed UV peak.  
However, our lag time analysis presents a slightly more complex picture.
Even in our metal-rich, massive galaxies at $\log_{10}(M_{\star}/{\rm M}_{\odot})>9$, the bluest UV slopes coincide with the star formation burst peaks, whereas the largest observed offsets occur tens of Myr later.
This difference may reflect the shorter time intervals between snapshots available with {\sc FIRE}.  
Since FLARES only analysed snapshots at integer redshifts, the evolution following a burst of star formation may not be sufficiently sampled to capture the timing of these changes.
However, our results suggest that dust-obscuration-driven offsets, which tend to peak around $20$~Myr before the star formation, can contribute to offsets during these bluer phases.

Simulations have shown that differential dust attenuation can produce apparent offsets between rest-UV and dust continuum emission \citep[e.g.][]{Behrens2018, Arata2019, Cochrane2019}, by allowing UV photons to preferentially escape along low column density channels, while FIR emission remains predominantly produced in the densest dusty regions where the rest-UV is obscured.  
In the Cosmic Dawn III simulations, \cite{Ocvirk2025} found that offsets increase with halo mass and rest-frame UV magnitude, reaching up to $\sim2$~kpc in their most massive ($\log_{10}(M_{\star}/{\rm M}_{\odot})>10$) galaxies, comparable to observed high-redshift galaxies.  
They attribute these offsets primarily to strong dust extinction in the central regions of galaxies, which shifts the observed UV peak away from the dust continuum peak even though the underlying dust and stellar mass spatial distributions remain aligned.
Our results support this interpretation for the massive end of our sample at $\log_{10}(M_{\star}/{\rm M}_{\odot})>8$, where the dust-obscuration-driven offsets account for an increasing fraction of the observed offset size.  
However, our results show that this picture is incomplete.
Even above $\log_{10}(M_{\star}/{\rm M}_{\odot})\simeq8$ when dust-obscuration-driven offsets begin to emerge, intrinsic offsets remain important in a significant fraction ($>50$ per cent) of galaxies, demonstrating that dust obscuration alone is insufficient to explain all the observed offset sizes.  
This difference could be a result of the different spatial scales at which the simulations resolve the interaction between stellar feedback and the ISM.
In {\sc FIRE}, we resolve the ISM and stellar feedback on sub-pc spatial scales, potentially allowing for the contribution of feedback-driven redistribution of the gas and the sensitivity to feedback from bursty star formation to be greater, thus increasing the likelihood of observing intrinsic UV-FIR offsets.
\cite{Ocvirk2025} find that the dust and stellar mass distribution remain largely aligned at their coarser spatial resolution ($1.65$ proper kpc at $z=6$), leading them to attribute the offsets to obscuration alone. 
We also note that the radiative transfer treatments differ between the simulations.  
Although Cosmic Dawn III has a dynamically evolving dust model that is coupled to the gas and metal evolution, \cite{Ocvirk2025} use a one-dimensional line-of-sight radiative transfer calculation which neglects the effects of scattering, whereas we use the three-dimensional {\sc SKIRT} radiative transfer code.
The latter provides a more sophisticated treatment of the dust geometry, which may influence the relative contribution of dust-obscuration-driven offsets.  

Our results also bridge the gap between high-redshift galaxies and the massive ($\log_{10}(M_{\star}/{\rm M}_{\odot})\sim11$), heavily dust-obscured galaxies at $z<5$.
Extrapolating our trends to stellar masses $\log_{10}(M_{\star}/{\rm M}_{\odot})~>~10$, where dust reservoirs are even larger, suggests that offsets should become nearly ubiquitous and that dust obscuration can be expected to be the dominant driver of these offsets.
Indeed, both observations and simulations of massive dusty star-forming galaxies and SMGs at $z<5$ find offsets are commonplace \citep[e.g.][]{Chapman2005, Capak2008, Riechers2010, Riechers2014, Cochrane2019, Cochrane2021, Hodge2012, Hodge2014, Hodge2016, Hodge2019, ChenChenJian2017, Chen2020, Rivera2018, Cheng2020}.
In these galaxies, UV-FIR offsets are thought to arise primarily due to UV photons preferentially escaping along lower extinction sightlines or holes in the dust distribution \citep[][]{Cochrane2019}, producing clumpy rest-UV morphologies.
This may also have implications for the results of SED fitting, though \cite{Haskell2023} argued that large UV-FIR offsets do not necessarily invalidate the energy-balance assumptions used in integrated SED fitting.
In theory, both intrinsic offsets driven by stellar feedback and dust obscuration-driven offsets can preserve global energy balance within a galaxy.
However, we speculate that spatially-resolved SED fitting that assumes local energy balance may remain applicable in higher-mass systems when the observed offsets are primarily driven by dust obscuration.
However, at lower stellar masses, where intrinsic offsets driven by stellar feedback dominate, or in individual higher-mass sources where intrinsic offsets remain significant, the UV- and FIR-emitting regions no longer originate from the same spatial location, implying the assumption of local energy balance may become invalid.
Further tests are needed to investigate this.
Overall, our results support a continuous transition with stellar mass from feedback-driven intrinsic offsets at low stellar masses to predominantly dust-obscuration-driven offsets in massive systems, while also demonstrating that both mechanisms can contribute across the upper end of the stellar mass range we study.  

\begin{figure}
    \centering
    \includegraphics[width=\columnwidth]{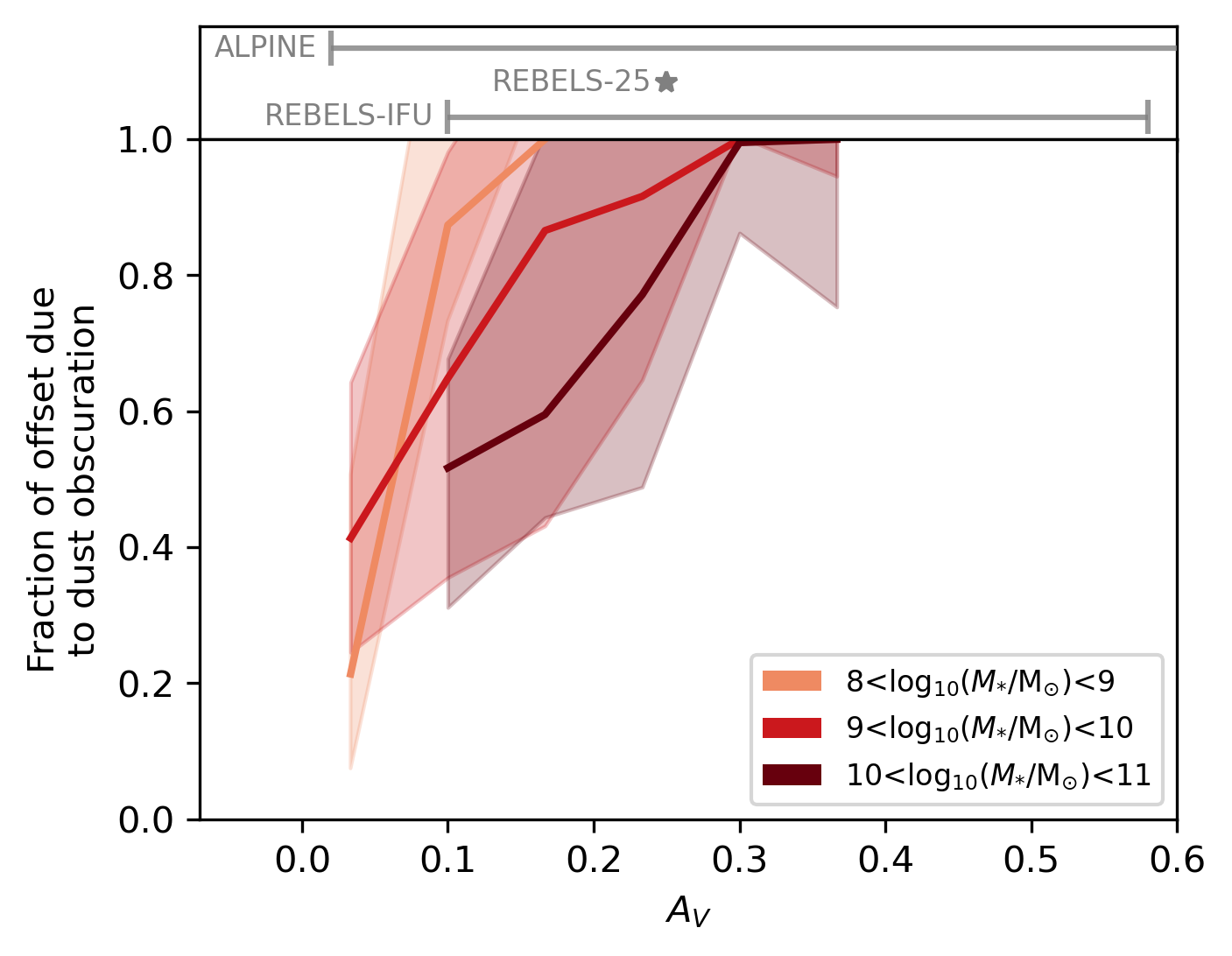}
    \includegraphics[width=\columnwidth]{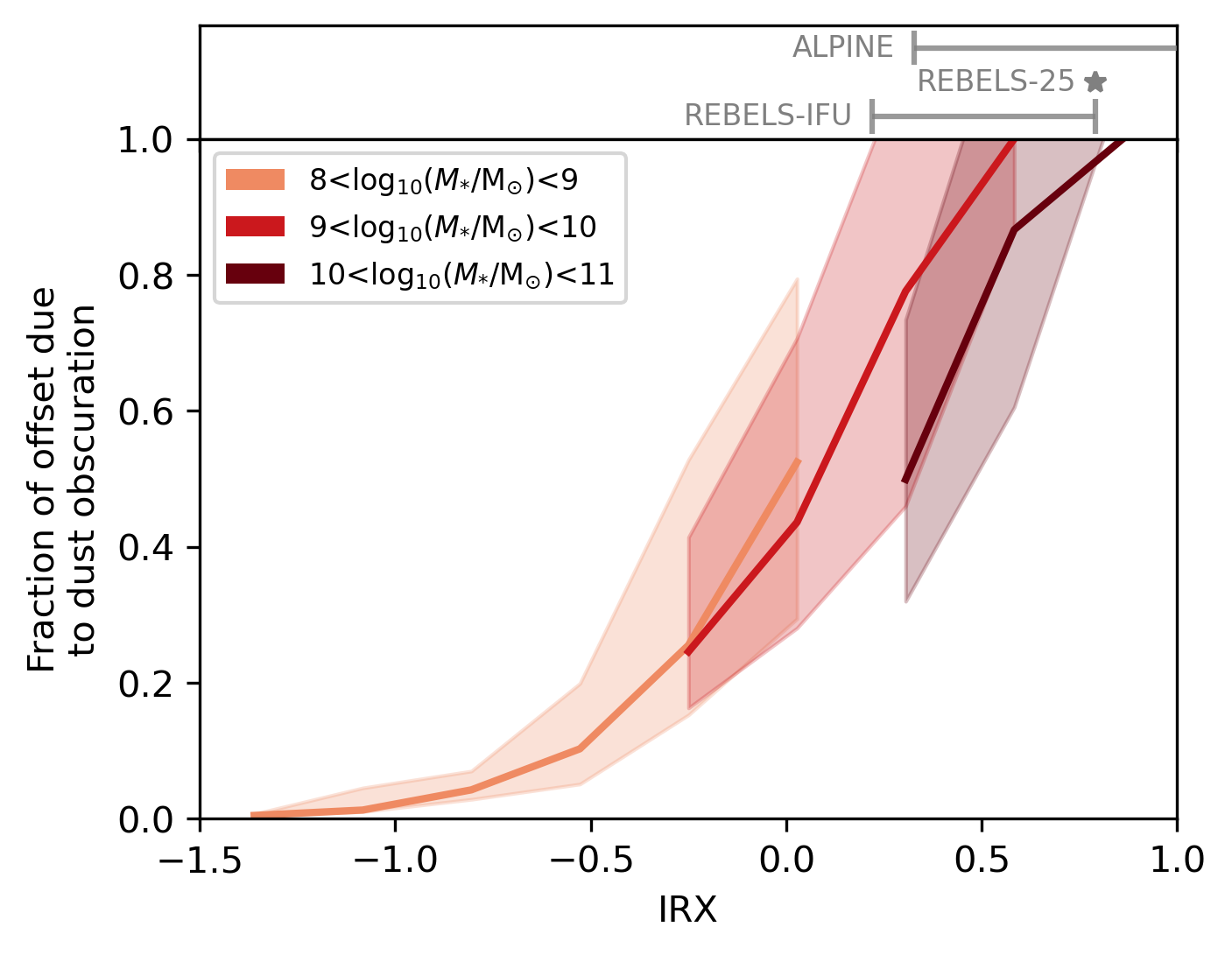}
    \caption{
    The fraction of the observed UV-FIR spatial offset caused by dust obscuration as a function of $A_{\rm V}$ (top) or the infrared excess (IRX $=\log_{10}(L_{\rm IR}/L_{\rm UV})$, bottom), for galaxies with $\log_{10}(M_{\star}/M_\odot)>8$. 
    We split the sample into three stellar mass bins, shown in progressively darker colours.
    The shaded regions indicate the $16^{\rm th}-84^{\rm th}$ percentile range in each $A_{\rm V}$ or IRX bin. 
    The strong correlations suggest that, in the stellar mass regime where intrinsic and dust-obscuration-driven offsets both contribute, these parameters can be used to estimate the fractional contribution of dust obscuration to the total observed UV-FIR offset in individual galaxies.
    The $A_{\rm V}$ and IRX ranges of the REBELS-IFU \citep{Fisher2026} and ALPINE \citep{Bethermin2020, Fudamoto2020, Boquien2022} samples are shown. 
    The position of REBELS-25 (star) is consistent with the multiwavelength morphology of this source, which strongly suggests that its UV-FIR spatial offset is driven entirely by strong dust obscuration in the central regions.
    }
    \label{fig:offset_R_Av_vs_mass}
\end{figure}

\subsection{Distinguishing intrinsic and dust-obscuration-driven offsets in observations}
Finally, since both intrinsic and dust-obscuration-driven offsets contribute at $\log_{10}(M_{\star}/M_\odot)\gtrsim8$ (Fig.~\ref{fig:percentage_offset_int_vs_obs}), we next investigated whether the dominant mechanism driving the UV-FIR offset in an individual galaxy could be determined from other observable quantities.  
We therefore investigated whether any observable properties correlated with the fraction of the observed offset that is caused by dust obscuration.

The IRX ratio IRX$=\log_{10}(L_{\rm IR}/L_{\rm UV})$ and $A_V$ showed the strongest correlations with the fraction of the observed offset caused by dust.
We show this in Fig.~\ref{fig:offset_R_Av_vs_mass} for three stellar mass bins at $\log_{10}(M_{\star}/{\rm M}_{\odot})~>~8$.
$\beta_{\rm UV}$, which is sometimes used to infer $A_{\rm V}$, exhibited a slightly weaker correlation.
For consistency with typical observational methods, we assumed a fixed dust temperature ($T_{\rm dust} = 46$~K) and dust emissivity index ($\beta_{\rm dust} = 2.0$) to calculate {\Lir} from the modelled $158~\mu$m flux density of the simulated sources.
We do this to enable a more direct comparison to the observations, even though we have the full FIR SED since, in the absence of multiband ALMA data, these quantities have to be assumed in observations. 
We also note that \cite{Ma2019} find that the relationship between IR luminosity and ALMA Band 6 flux densities in the {\sc FIRE} high-redshift suite at $z\sim6$ is consistent with optically thin modified blackbody models with dust temperatures between 45 and 60~K.

These correlations are physically expected since {\irx}, $A_{\rm V}$, and $\beta_{\rm UV}$ trace the degree to which stellar light has been reprocessed by the dust.  
IRX is our preferred diagnostic because it is generally more robustly derived from observations than $A_V$, which is degenerate with other dust properties, such as the dust attenuation curve slope in SED fitting, and may be underestimated when the rest-UV emission is dominated by brighter, less obscured regions.  
Other studies have also found that dust-star geometry is the major source of variation in IRX on the {\irxb} diagram \citep[e.g.][]{Popping2017b}, with \cite{Liang2021} showing that {\irx} values are mainly determined by UV optical depth and dust-star geometry rather than total dust mass. 
This highlights that {\irx} is sensitive to the degree to which the light from the stellar population is affected by obscuration, rather than simply the total amount of dust present. 

In Fig.~\ref{fig:offset_R_Av_vs_mass} we also show the range of IRX values for the REBELS-IFU sample \citep[$9<$\lmstar$<10$;][]{Fisher2026} and the ALPINE sample \citep[$9\lesssim$\lmstar$<11$;][]{Bethermin2020, Fudamoto2020}, assuming either the same dust temperature and emissivity or using values derived from multiband data when available.
For the REBELS-IFU galaxies, the measured IRX values ($0.2-0.8$) imply that approximately 60 to 100 per cent of the observed offset sizes can be attributed to dust.
Similarly, in the ALPINE sources, between 50 and 100 per cent of the observed offset sizes are dust-driven.
Thus, dust-obscuration-driven offsets dominate in these galaxies, although intrinsic offsets still contribute to the observed offset sizes in the galaxies with lower IRX values.  

In Fig.~\ref{fig:offset_R_Av_vs_mass}, we also show the position of REBELS-25 (\lmstar$=9.07$) as a well-studied example source.
The multiwavelength observations of this source show it has a morphology suggestive of a highly obscured central region with strong dust continuum and {\cii}emission, surrounded by UV-bright clumps \citep[][]{Rowland2024, Rowland2026}.
This suggests that the observed offset of REBELS-25 is produced entirely by dust obscuration in the central regions, consistent with the prediction we would make from our simulation analysis and trends with stellar mass and IRX. 
Its $A_V$ value of 0.25 implies a dust-obscuration contribution of approximately $90$ per cent, broadly consistent with the $100$ per cent contribution inferred from IRX within the uncertainties.  
This small difference likely reflects the fact that the rest-UV light is dominated by the brighter, less obscured clumps, and that in scenarios with high optical depths {\irx} is the more reliable diagnostic.   
Our approach provides a more direct and potentially more observationally robust way of determining whether the UV and FIR emission are intrinsically co-spatial than integrated diagnostics such as the molecular index of \cite{Ferrara2022} (see Appendix~\ref{sec:molecular_index}).
We have therefore provided a framework using IRX to distinguish between intrinsic and dust-obscuration-driven UV-FIR offsets, allowing observers to identify the underlying physical mechanism driving the observed offsets in high-redshift galaxies.

\section{Conclusions}
\label{sec:summary} 

In this work, we analysed UV-FIR spatial offsets in haloes from the {\sc FIRE} high-redshift suite at $z=12-5$ \citep{Ma2018, Ma2019, Ma2020}, which reach halo masses of $\log_{10}(M_{\rm halo}/{\rm M}_{\odot})=11-12$ by their final redshift ($z_{\rm final}=5, 7, 9$, for different haloes).  
Using 26 haloes and seven lines-of-sight for each snapshot, we investigated the prevalence of these offsets, their temporal evolution, and the physical mechanisms driving them. 
The main conclusions of this work are:

\begin{itemize}
    \item We evaluated a range of methods for quantifying UV-FIR spatial offsets in the {\sc FIRE} simulations.  To enable comparison with observations and other simulation results, we primarily adopted the peak-to-peak offset measured from images convolved to \emph{JWST} and ALMA ($0.4''$ beam FWHM) resolution, consistent with current high-redshift observational capabilities.  However, we caution that this metric does not always capture the spatial differences between the rest-UV and FIR emission morphologies. The Wasserstein metric provides a more comprehensive measure of the spatial difference between the morphologies, as it accounts for the full spatial distribution of both the rest-UV and FIR emission.
    \item UV-FIR offsets are common in the {\sc FIRE} haloes in our sample, with only $\simeq27$ per cent of snapshots exhibiting median offsets $<0.5$~kpc.
    {\sc FIRE} naturally reproduces the range of offset sizes measured in observations at comparable stellar masses ($\log_{10}(M_{\star}/{\rm M}_{\odot})\gtrsim8$). 
    After applying the observational selection cuts from the REBELS and ALPINE surveys, the {\sc FIRE} simulations reproduce the observed offset size distributions well.
    The median offsets of REBELS/ALPINE-like snapshots are larger than those of the full parent sample of {\sc FIRE} snapshots at the same redshifts, consistent with the observational bias towards UV-bright, massive galaxies. 
    \item The median size and prevalence of UV-FIR offsets increase with stellar mass, with the percentage of snapshots with an offset of at least $0.5$~kpc increasing from $<10$ per cent at $\log_{10}(M_{\star}/{\rm M}_{\odot})\simeq5.5$ to almost $100$ per cent by $\log_{10}(M_{\star}/{\rm M}_{\odot})\simeq10.5$.
    Stellar mass is the strongest predictor of offset prevalence, although related trends are seen with other galaxy properties: offsets are more common at lower redshift, in brighter, redder, more attenuated galaxies, and during less bursty phases of star formation.  
    \item At stellar masses $\log_{10}(M_{\star}/{\rm M}_{\odot})\lesssim8$, observed UV-FIR spatial offsets are almost exclusively caused by intrinsic physical separations between the rest-UV and FIR emitting regions.  Above $\log_{10}(M_{\star}/{\rm M}_{\odot})\simeq8$, dust-obscuration-driven offsets become increasingly important, although intrinsic offsets continue to make a significant contribution, remaining dominant on average up to $\log_{10}(M_{\star}/{\rm M}_{\odot})\simeq9.5$.    
    \item We performed a one-dimensional cross-correlation analysis between SFR$_{20}$ and other galaxy physical properties to investigate how they vary with galaxy evolutionary phase and to provide insight into the underlying physical processes driving offsets.
    The rest-UV and FIR fluxes and $\beta_{\rm UV}$ exhibited approximately zero lag times relative to the recent star-formation rate.
    In contrast, the rest-UV and FIR half-light radii and the observed UV-FIR spatial offsets exhibited delayed responses, with characteristic lag times of $\simeq40$~Myr.  
    Intrinsic offsets showed similar lag times of $\simeq40$~Myr, providing evidence that energy and momentum injection from supernova feedback drives the spatial separation of UV- and FIR-emitting regions.  
    However, dust-obscuration-driven offsets traced the build-up of cool, dense gas, leading recent star formation by $\simeq20$~Myr, and peaked before SFR bursts, consistent with this dust-rich gas fueling subsequent star formation.   
    \item
    We demonstrated that the infrared excess (IRX) of a given galaxy can be used to distinguish between the physical mechanisms driving UV-FIR offsets in observations.  
    Galaxies with higher IRX values have a greater contribution from dust-obscuration-driven offsets.
    Applying this framework to the REBELS-IFU sample suggests that dust obscuration accounts for between 60 and 100 per cent of their observed offset sizes, and that dust obscuration alone can account for all of the offset in REBELS-25, consistent with the observed morphology of this galaxy.  
\end{itemize}

We have shown that the physical origin of UV-FIR spatial offsets is primarily determined by stellar mass, transitioning from stellar feedback-driven intrinsic offsets dominating at low stellar masses ($\log_{10}(M_{\star}/{\rm M}_{\odot})\lesssim8$) to increasingly dust-obscuration-driven offsets at higher masses.
We have thus provided a framework for the interpretation of the increasing number of spatially resolved \emph{JWST} and ALMA observations of high-redshift galaxies, enabling observers to link observed multiwavelength morphologies to the underlying physical processes that drive the evolution of stars, gas, and dust.  
From the observational side, larger samples are needed to improve the statistics around offset prevalence, combined with deeper, high-resolution ALMA observations to detect the faint dust emission associated with the largest offsets and to improve the completeness in the lower mass regime. 
With the simulations, it would be interesting to investigate the sensitivity of our results to the adopted dust model to see if we can gain any insight into the dust grain composition at high redshift.
Further extensions to this work could also include a detailed investigation into the impact of mergers and AGN feedback on UV-FIR offsets, and whether spatial offsets are also found between other emission line tracers.
In addition, the impact of UV-FIR offsets, particularly in the case of intrinsic ones, on results that assume energy balance, such as spatially resolved SED fitting, needs further investigation.  

\section*{Acknowledgements}
We thank the authors of \cite{Mitsuhashi2023b} and \cite{Killi2024} for providing us with the individual UV-FIR offset measurements for the CRISTAL and ALPINE galaxies.  
We thank Si\^an Phillips for providing us with the reduced REBELS-HR ALMA dust continuum data. 

RB acknowledges support from an STFC Ernest Rutherford Fellowship [grant number ST/T003596/1].
RKC is grateful for support from the Leverhulme Trust via the Leverhulme Early Career Fellowship.
DAA acknowledges support from NSF CAREER award AST-2442788, NASA grant ATP23-0156, STScI grants JWST-AR-04357.001-A and JWST-AR-05366.005-A, an Alfred P. Sloan Research Fellowship, and Cottrell Scholar Award CS-CSA-2023-028 by the Research Corporation for Science Advancement. 
MS acknowledges support from the European Research Commission Consolidator Grant 101088789 (SFEER), from the CIDEGENT/2021/059 grant by Generalitat Valenciana, and from project PID2023-149420NB-I00 funded by MICIU/AEI/10.13039/501100011033 and by ERDF/EU.

\section*{Data Availability}
The data used in this manuscript will be made available to others upon reasonable request to the authors.  


\bibliographystyle{mnras}
\bibliography{bibtex_01Dec26} 



\appendix

\section{REBELS-HR UV-FIR offsets}
\label{appendix:REBELS-HR_offsets}
To enable comparison with the latest higher-resolution offset measurements now possible with \textit{JWST} and high-resolution ALMA observations, we also measured the UV-FIR offsets in the REBELS-HR galaxies using a method consistent with our \emph{JWST}-ALMA peak-to-peak method. 
We used NIRCam observations (F115W or F150W) of the rest-UV emission (PID 6480; P.I. Schouws, PID 6036; P.I. Hodge) and ALMA Band 6 observations of the dust continuum.
The details of the dust continuum data reduction will be presented in Phillips et al. (in prep.), but for most sources the lower-resolution original REBELS observations were combined with the higher-resolution follow-up data (except for COS-3018/REBELS-P8 and REBELS-25), using Briggs weighting\footnote{Compared to natural weighting, Briggs weighting gives longer baselines higher weights, generally resulting in smaller beam sizes but higher noise values.} with a circularised beam, with the exception of REBELS-08, where natural weighting is used due to the low signal-to-noise ratio. 
The dust continuum of REBELS-P6 (COS-2987) was not detected, and REBELS-29-2 was undetected in the rest-UV.  
To obtain the error on the peak pixel, we measured the noise in the background region surrounding the source and performed a Monte Carlo simulation, adding noise over 1000 iterations, and calculated the standard deviation of the shifts in the peak pixel position.  
We assumed a conservative absolute astrometric error of one pixel for the NIRCam imaging rather than the typical assumption of  $\simeq10$~per cent of a pixel based on our comparisons of source positions to ground-based VISTA imaging.  
We calculated the absolute astrometric error for the ALMA observations using FWHM$_{\rm beam}$/(SNR$\times0.9$), where FWHM$_{\rm beam}$ is the ALMA beam FWHM and SNR is the signal-to-noise ratio of the source.  
The dominant uncertainty in the offset comes from the peak position of the ALMA dust continuum. 
The offset values we obtained are consistent within the uncertainties with those presented in \cite{Inami2022}, although the uncertainties on the individual offsets are relatively large. 
Nevertheless, the measured values themselves do show some differences from those in \cite{Inami2022}.
This likely reflects the improved spatial resolution of our observations, which allow us to resolve these clumpy galaxies on smaller spatial scales, and can cause shifts in the observed peak flux positions.

\begin{table}
    \centering
    \begin{tabular}{c|c}
    \hline
    Galaxy & UV-FIR offset (arcsec) \\
    \hline
    \hline
        REBELS-05	& $0.05	\pm 0.09$ \\
        REBELS-08	& $0.50	\pm 0.55$ \\
        REBELS-18	& $0.65	\pm 0.35$ \\
        REBELS-25	& $0.50	\pm 0.06$ \\
        REBELS-29	& $0.12	\pm 0.10$ \\
        REBELS-29-2	& Rest-UV undetected \\
        REBELS-38	& $0.59	\pm 0.36$ \\
        REBELS-P6	& Dust continuum undetected \\
        REBELS-P7	& $0.35	\pm 0.15$ \\
        REBELS-P8	& $0.42	\pm 0.16$ \\
    \hline
    \end{tabular}
    \caption{UV-FIR offsets for the REBELS-HR galaxies. The majority of these massive galaxies exhibit significant offsets, and the measured offsets are consistent with those presented in \citet{Inami2022}, which were measured from lower-resolution observations.}
    \label{tab:placeholder}
\end{table}

\section{{Offset prevalence as a function of redshift and dust mass}}
\label{appendix:offsets_vs_z_Mdust}

\begin{figure}
    \centering
    \includegraphics[width=\linewidth]{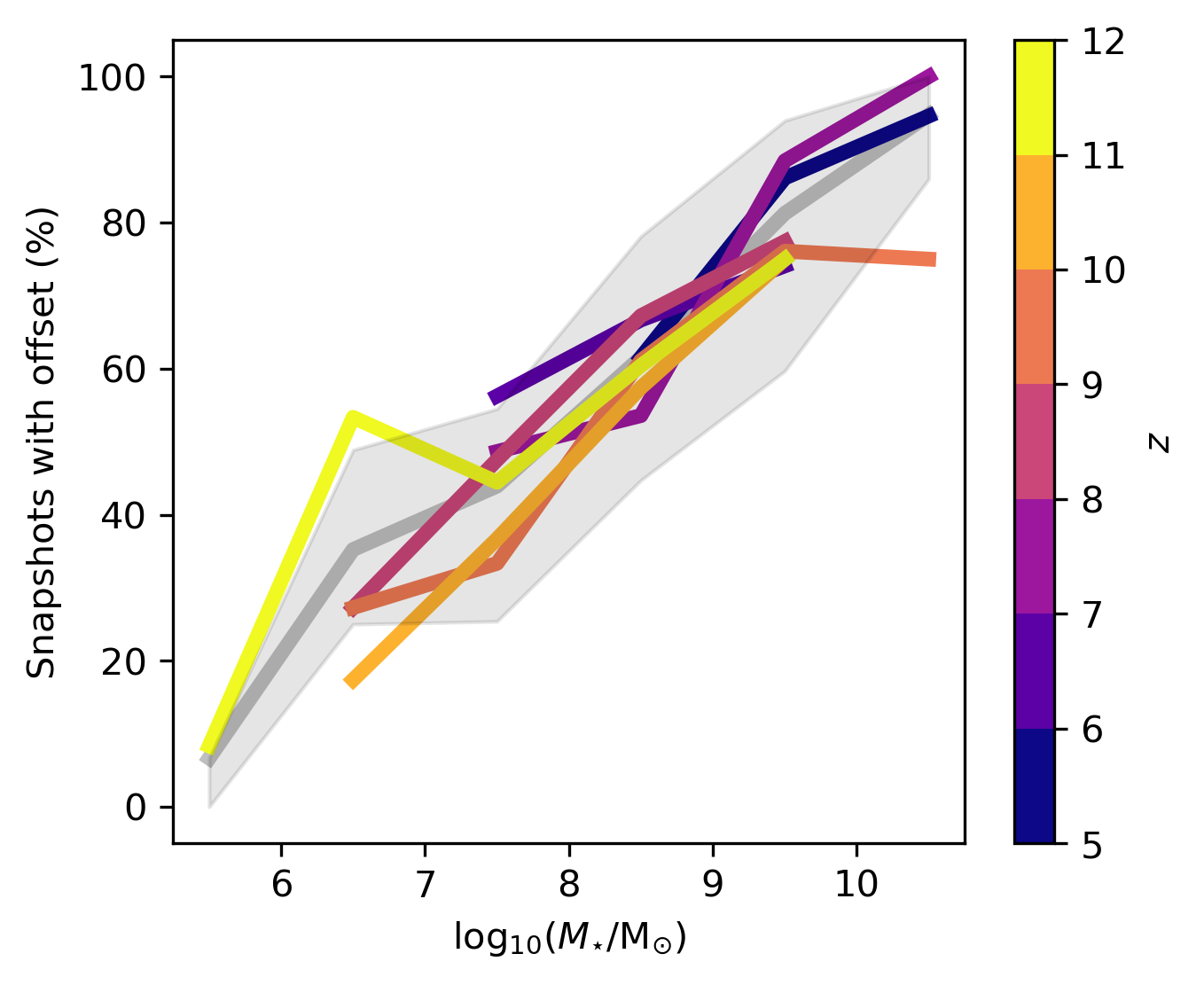}
    \caption{
    Percentage of snapshots exhibiting UV-FIR spatial offsets greater than $0.5$~kpc as a function of stellar mass, split into redshift bins, as indicated by the colourbar.  
    The correlation between offset prevalence and stellar mass shows no strong redshift dependence, with all lines being consistent with the trend for all snapshots from Fig.~\ref{fig:percentage_offset_vs_mass} shown in grey.
    The only redshift trend is the fact that lower stellar mass snapshots tend to reside at higher redshifts. }
    \label{fig:offsets_vs_mass_z_split}
\end{figure}

In Fig.~\ref{fig:offsets_vs_mass_z_split} we show the percentage of snapshots that exhibit observed offsets greater than $0.5$~kpc as a function of stellar mass, like Fig~\ref{fig:percentage_offset_vs_mass}, but with the snapshots also binned by redshift.
We see no strong redshift dependence of the trend, other than the expected fact that lower stellar mass snapshots tend to reside at higher redshifts. 
The trend in each redshift bin is consistent with the trend for all redshift snapshots found in Fig~\ref{fig:percentage_offset_vs_mass}, which is shown by the grey shaded region.

\begin{figure}
    \centering
    \includegraphics[width=\linewidth]{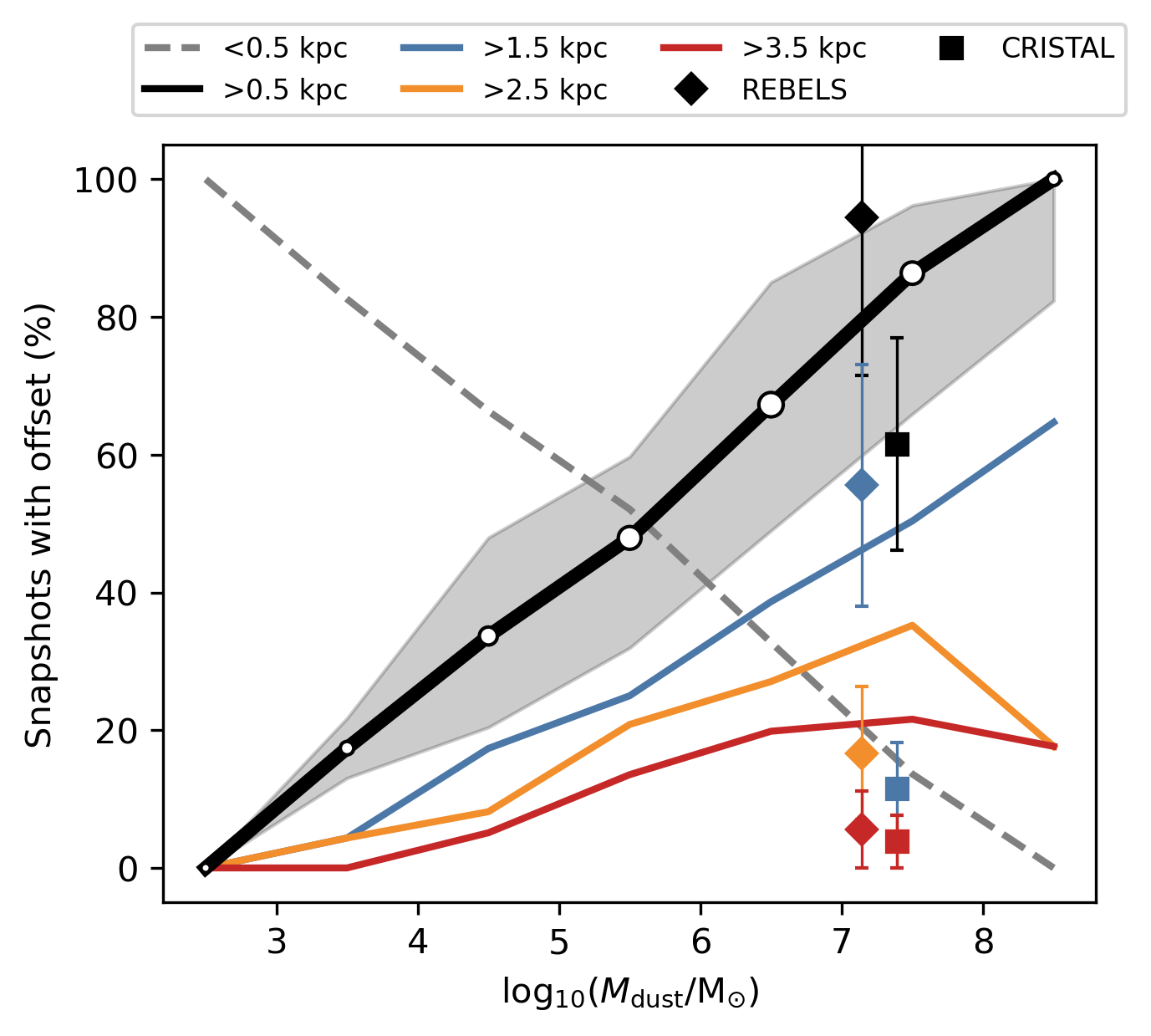}
    \includegraphics[width=\linewidth]{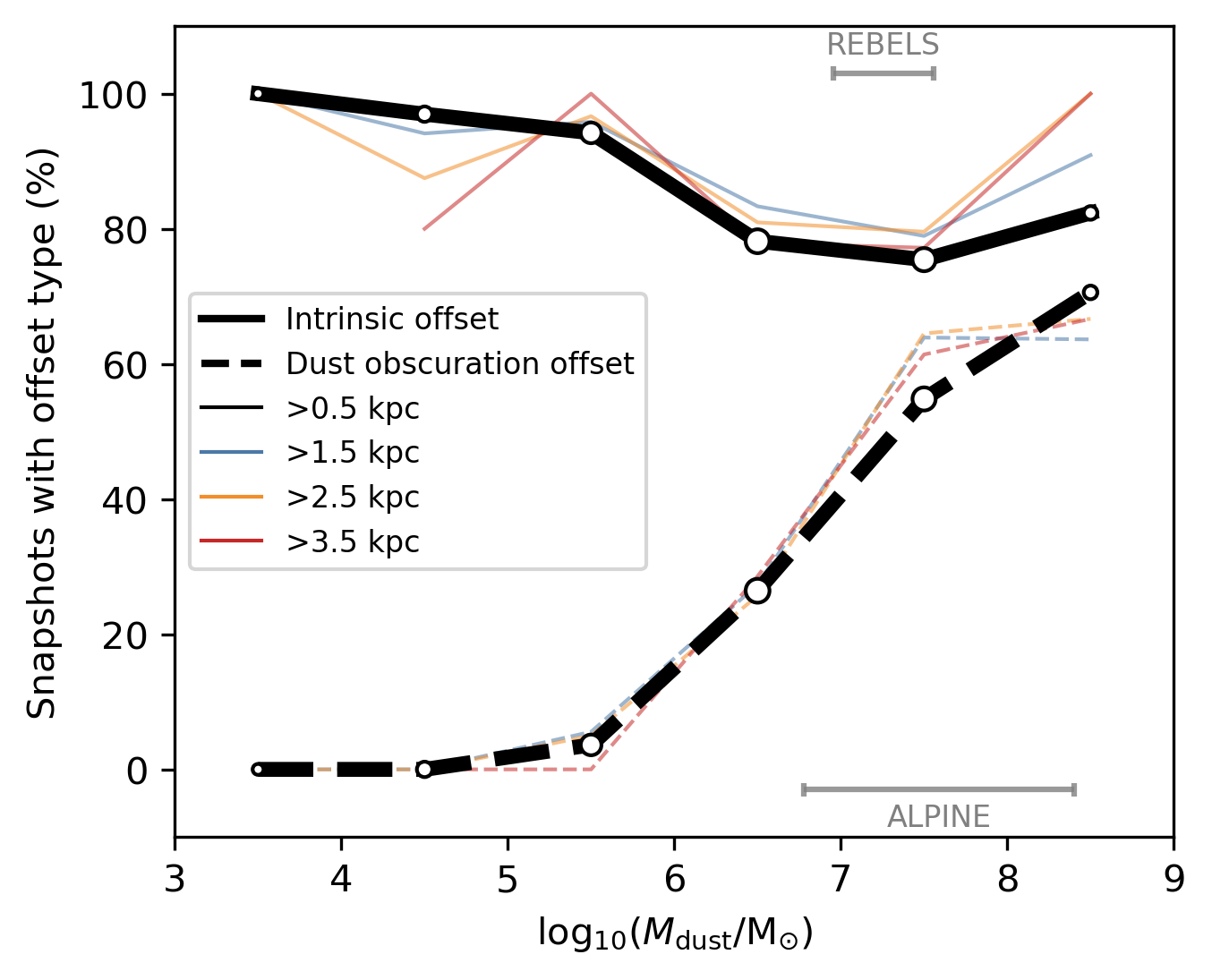}
    \includegraphics[width=\linewidth]{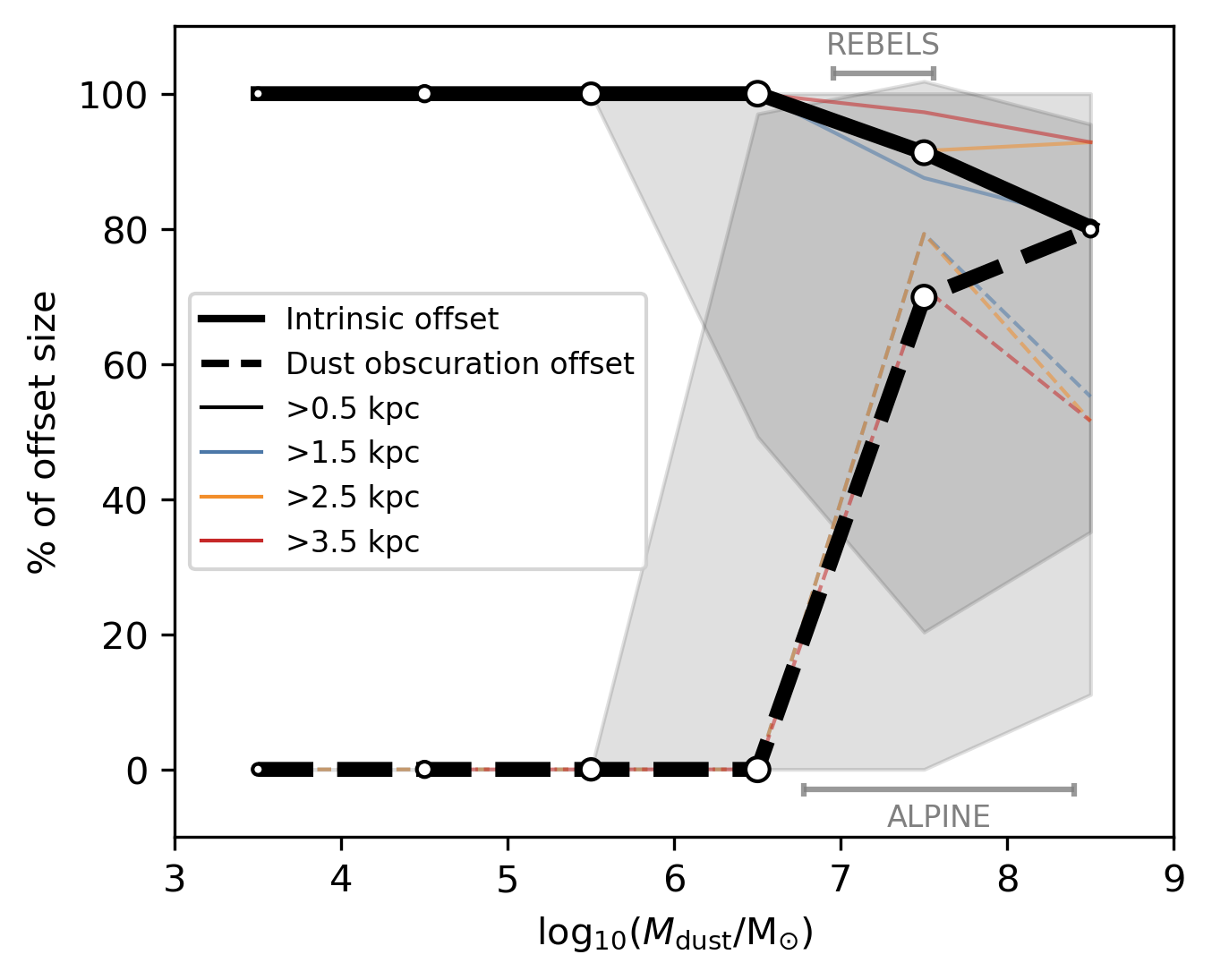}
    \caption{Same as Fig.~\ref{fig:percentage_offset_vs_mass} (top), Fig.~\ref{fig:percentage_offset_int_vs_obs} (middle), and Fig.~\ref{fig:percentage_offset_size_int_vs_obs} (bottom), but as a function of dust mass instead of stellar mass.  Offset prevalence increases with increasing dust mass and dust-obscuration-driven offsets begin to emerge around $\log_{10}(M_{\rm dust}/{\rm M}_{\odot})\simeq5.5$.
    We also indicate the dust masses for the REBELS and ALPINE galaxies \citep{Sommovigo2022, Sommovigo2022b}.
    }
    \label{fig:offsets_vs_dust_mass}
\end{figure}

For completeness, Fig.~\ref{fig:offsets_vs_dust_mass} presents the equivalent of Figs.~\ref{fig:percentage_offset_vs_mass},~\ref{fig:percentage_offset_int_vs_obs}, and~\ref{fig:percentage_offset_size_int_vs_obs} as a function of dust mass. 
These show similar trends to the results plotted as a function of stellar mass, demonstrating that the increasing importance of dust-obscuration-driven offsets does indeed follow the build-up of dust mass, with dust-obscuration-driven offsets beginning to emerge at $\log_{10}(M_{\rm dust}/{\rm M}_{\odot})\simeq 5.5$.
For the REBELS and ALPINE observational results, we use the dust masses derived via the {\sc [CII]}-based method, which assumes a fixed dust-to-gas ratio, from \cite{Sommovigo2022, Sommovigo2022b}.  
We note that dust masses can also be derived from observations using modified black-body fits to the FIR continuum data, which, in the absence of multiband ALMA data, requires an assumption about the dust temperature.

\section{The molecular index and UV-FIR spatial offsets}
\label{sec:molecular_index}
\begin{figure}
    \centering
    \includegraphics[width=\linewidth]{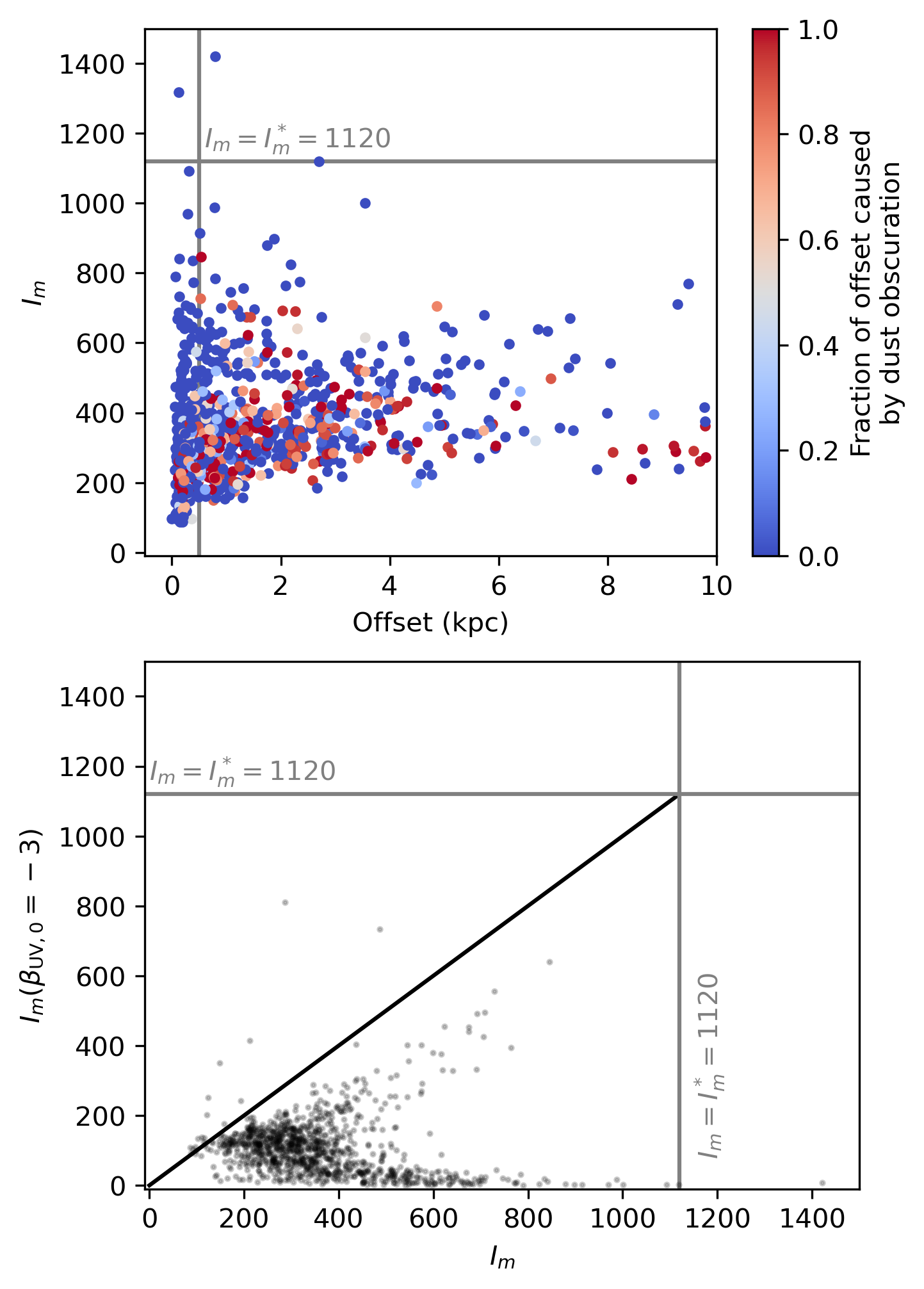}
    \caption{The top panel shows the molecular index, $I_m$, as a function of \textit{JWST}-ALMA peak-to-peak UV-FIR offset for the {\sc FIRE} snapshots.  The correlation between these parameters is weak (Pearson correlation coefficient r=0.07, p-value=0.03), demonstrating that $I_m$ is not a direct proxy for the spatial offset between the UV- and FIR-emitting regions.  Only three snapshots reach the threshold of $I_m>1120$, which is considered indicative of spatially-decoupled UV- and FIR-emitting regions.  The points are coloured by the fraction of the observed offset that is caused by dust obscuration.  The bottom panel compares the $I_m$ values recovered assuming an intrinsic slope of $\beta_{\rm UV, 0}=-3$ with the true $I_m$ values.  The significant deviation from the one-to-one line and the scatter highlight how challenging it is to recover $I_m$ from observations, mainly due to the temporal variations in the observationally unknown intrinsic UV slope.
    }
    \label{fig:molecular_index}
\end{figure}   

Diagnostics derived from integrated galaxy properties have been proposed as a means of determining whether UV and FIR emission in a galaxy are intrinsically co-spatial.  Here, we compare one such diagnostic, the molecular index of \cite{Ferrara2022}, with our spatially resolved measurements.
In \cite{Ferrara2022}, the molecular index, $I_m$, is defined as the ratio of the FIR $158~\mu$m ($F_{158}$) to UV $1500$~{\AA} ($F_{1500}$) flux divided by the difference between the observed and intrinsic rest-UV slopes, that is, the amount of reddening of the UV slope, $I_m=({\rm F_{158}/F_{1500}})/(\beta_{\rm UV}-\beta_{\rm UV, 0})$.
A high $I_m$ value, therefore, corresponds to a large UV-FIR flux ratio compared to the observed reddening of the rest-UV.
\cite{Ferrara2022} argue that values above a critical value $I_m>I_m^*\simeq1120$ cannot be produced by a single-phase dust geometry and require spatially-decoupled FIR and UV emitting regions.
They propose this occurs if the FIR emission is produced by optically thick, star-forming clumps and the UV emission is from more diffuse, less obscured regions.
In Fig.~\ref{fig:molecular_index}, we show that only three of our {\sc FIRE} snapshots have median $I_m$ values that reach this threshold of $I_m>1120$.
This demonstrates that significant UV-FIR spatial offsets do not necessarily result in high molecular index values. 
Of the three snapshots that reached the threshold, only two have an offset $>0.5$~kpc, although all three are dominated by the intrinsic offsets rather than dust-obscuration-driven offsets, consistent with the presence of spatially separated emitting regions. 
However, the majority of galaxies with large intrinsic offsets did not have large $I_m$ values.
This suggests that spatial separation alone is insufficient to produce high $I_m$ values, and that the FIR emission region must also be sufficiently FIR-bright and have a high enough optical depth compared to the UV-emitting region.  
The correlation between $I_m$ and observed offset is very weak, suggesting $I_m$ is not a direct proxy for UV-FIR offsets, consistent with what is seen in observations \citep{Inami2022}.
We also show in the lower panel of Fig.~\ref{fig:molecular_index} that $I_m$ is extremely sensitive to the assumed intrinsic rest-UV slope, $\beta_{\rm UV, 0}$. Assuming a fixed value of $\beta_{\rm UV, 0}=-3.0$ introduces significant scatter in $I_m$ and typically significantly underestimates its value. 
This highlights that it is challenging to accurately recover $I_m$ values from observations because $\beta_{\rm UV, 0}$ is unknown.
The scatter in $I_m$ is driven by its sensitivity to the denominator term, $\beta_{\rm UV}-\beta_{\rm UV, 0}$.
We see in individual simulated galaxies that $\beta_{\rm UV, 0}$ varies as a function of galaxy evolutionary phase, following similar temporal variation to $\beta_{\rm UV}$ (see Fig.~\ref{fig:1D_CC}) but remaining systematically bluer.
The molecular index, therefore, should be interpreted cautiously since a low $I_m$ value does not necessarily imply that the UV and FIR emission are co-spatial because galaxies with significant intrinsic offsets can still have $I_m<I_m^*$.
In addition, its extreme sensitivity to the assumption of intrinsic rest-UV slope makes it an unreliable observational probe.


\bsp	
\label{lastpage}
\end{document}